\PassOptionsToPackage{table}{xcolor}
\documentclass[sigconf,nonacm]{acmart}
\setcopyright{none}
\acmDOI{}
\acmISBN{}
\usepackage{amsmath,amsfonts,amsthm,mathtools,bm}
\usepackage{booktabs,multirow,tabularx}
\usepackage[inline]{enumitem}
\usepackage{graphicx}
\usepackage{tikz}
\usepackage[most]{tcolorbox}
\usepackage{placeins,multicol,float}
\usepackage{cuted}
\usepackage[capitalize,noabbrev]{cleveref}
\usepackage{needspace}
\usepackage{xspace}

\colorlet{paperchange}{black}
\colorlet{currentchange}{black}
\DeclareRobustCommand{\changed}[1]{\textcolor{paperchange}{#1}}
\DeclareRobustCommand{\rededit}[1]{\textcolor{currentchange}{#1}}
\newenvironment{paperchanges}{\color{paperchange}}{}
\newcommand{\updatedresult}[1]{\changed{\resultvalue{#1}}}

\hypersetup{hidelinks,keeppdfinfo}

\expandafter\def\csname tauResult:2pc-and-shaft-over-tau\endcsname{$3.95$--$5.17\times$}
\expandafter\def\csname tauResult:2pc-and-sigma-over-tau\endcsname{$1{,}400\times$}
\expandafter\def\csname tauResult:abstract-shaft-communication\endcsname{$2.31$--$4.33\times$}
\expandafter\def\csname tauResult:abstract-shaft-lan\endcsname{$2.90$--$4.02\times$}
\expandafter\def\csname tauResult:abstract-shaft-wan\endcsname{$2.51$--$3.58\times$}
\expandafter\def\csname tauResult:abstract-softmax-communication\endcsname{$16.43\times$}
\expandafter\def\csname tauResult:acc-bertlarge-sst2-tau-delta\endcsname{$-0.46$}
\expandafter\def\csname tauResult:acc-bertlarge-sst2-tau-fixed\endcsname{$93.92\%$}
\expandafter\def\csname tauResult:acc-cola-tau-delta\endcsname{$+0.0096$}
\expandafter\def\csname tauResult:acc-cola-tau-fixed\endcsname{$0.5874$}
\expandafter\def\csname tauResult:acc-lambada128-tau-delta\endcsname{$+0.39$}
\expandafter\def\csname tauResult:acc-lambada128-tau-fixed\endcsname{$32.91\%$}
\expandafter\def\csname tauResult:acc-lambada64-tau-delta\endcsname{$+0.43$}
\expandafter\def\csname tauResult:acc-lambada64-tau-fixed\endcsname{$27.11\%$}
\expandafter\def\csname tauResult:acc-qnli-tau-delta\endcsname{$-0.18$}
\expandafter\def\csname tauResult:acc-qnli-tau-fixed\endcsname{$90.59\%$}
\expandafter\def\csname tauResult:acc-sst2-tau-delta\endcsname{$-0.11$}
\expandafter\def\csname tauResult:acc-sst2-tau-fixed\endcsname{$92.55\%$}
\expandafter\def\csname tauResult:accuracy-bert-change\endcsname{$0.46$ percentage points}
\expandafter\def\csname tauResult:accuracy-cola-change\endcsname{$0.0096$}
\expandafter\def\csname tauResult:accuracy-lambada-change\endcsname{$0.43$ percentage points}
\expandafter\def\csname tauResult:bertbase-2pc-and-shaft\endcsname{$2.28\times10^{10}$}
\expandafter\def\csname tauResult:bertbase-2pc-and-sigma\endcsname{$8.55\times10^{12}$}
\expandafter\def\csname tauResult:bertbase-2pc-and-tau\endcsname{$5.76\times10^{9}$}
\expandafter\def\csname tauResult:bertbase-breakdown-online-comm\endcsname{1.11}
\expandafter\def\csname tauResult:bertbase-breakdown-online-time\endcsname{0.48}
\expandafter\def\csname tauResult:bertbase-breakdown-prep-comm\endcsname{0.10}
\expandafter\def\csname tauResult:bertbase-breakdown-prep-time\endcsname{1.11}
\expandafter\def\csname tauResult:bertbase-breakdown-storage\endcsname{4.45}
\expandafter\def\csname tauResult:bertbase-breakdown-tcomp\endcsname{1.58}
\expandafter\def\csname tauResult:bertbase-comm-reduction-vs-shaft\endcsname{$4.33\times$}
\expandafter\def\csname tauResult:bertbase-comm-reduction-vs-sigma\endcsname{$14.35\times$}
\expandafter\def\csname tauResult:bertbase-fixedw-comm-reduction-vs-shaft\endcsname{$8.77\times$}
\expandafter\def\csname tauResult:bertbase-lan-speedup-vs-shaft\endcsname{$3.64\times$}
\expandafter\def\csname tauResult:bertbase-lan-speedup-vs-sigma\endcsname{$9.56\times$}
\expandafter\def\csname tauResult:bertbase-shaft-comm\endcsname{5.23}
\expandafter\def\csname tauResult:bertbase-shaft-fixedw-comm\endcsname{4.43}
\expandafter\def\csname tauResult:bertbase-shaft-lan\endcsname{15.82}
\expandafter\def\csname tauResult:bertbase-shaft-wan\endcsname{37.37}
\expandafter\def\csname tauResult:bertbase-shaft-weight-share\endcsname{$15.4\%$}
\expandafter\def\csname tauResult:bertbase-sigma-comm\endcsname{17.33}
\expandafter\def\csname tauResult:bertbase-sigma-keygen-time\endcsname{3.33}
\expandafter\def\csname tauResult:bertbase-sigma-lan-lower-bound\endcsname{41.49}
\expandafter\def\csname tauResult:bertbase-tau-comm\endcsname{1.21}
\expandafter\def\csname tauResult:bertbase-tau-fixedw-comm\endcsname{0.505}
\expandafter\def\csname tauResult:bertbase-tau-lan\endcsname{4.34}
\expandafter\def\csname tauResult:bertbase-tau-wan\endcsname{10.50}
\expandafter\def\csname tauResult:bertbase-tau-weight-share\endcsname{$58.2\%$}
\expandafter\def\csname tauResult:bertbase-wan-speedup-vs-shaft\endcsname{$3.56\times$}
\expandafter\def\csname tauResult:bertbase-weight-elements\endcsname{107{,}796{,}480}
\expandafter\def\csname tauResult:bertlarge-2pc-and-shaft\endcsname{$6.07\times10^{10}$}
\expandafter\def\csname tauResult:bertlarge-2pc-and-sigma\endcsname{$2.28\times10^{13}$}
\expandafter\def\csname tauResult:bertlarge-2pc-and-tau\endcsname{$1.53\times10^{10}$}
\expandafter\def\csname tauResult:bertlarge-breakdown-online-comm\endcsname{3.16}
\expandafter\def\csname tauResult:bertlarge-breakdown-online-time\endcsname{1.16}
\expandafter\def\csname tauResult:bertlarge-breakdown-prep-comm\endcsname{0.26}
\expandafter\def\csname tauResult:bertlarge-breakdown-prep-time\endcsname{2.70}
\expandafter\def\csname tauResult:bertlarge-breakdown-storage\endcsname{12.07}
\expandafter\def\csname tauResult:bertlarge-breakdown-tcomp\endcsname{3.87}
\expandafter\def\csname tauResult:bertlarge-comm-reduction-vs-shaft\endcsname{$4.15\times$}
\expandafter\def\csname tauResult:bertlarge-comm-reduction-vs-sigma\endcsname{$13.64\times$}
\expandafter\def\csname tauResult:bertlarge-fixedw-comm-reduction-vs-shaft\endcsname{$9.33\times$}
\expandafter\def\csname tauResult:bertlarge-lan-speedup-vs-shaft\endcsname{$3.62\times$}
\expandafter\def\csname tauResult:bertlarge-lan-speedup-vs-sigma\endcsname{$9.88\times$}
\expandafter\def\csname tauResult:bertlarge-shaft-comm\endcsname{14.23}
\expandafter\def\csname tauResult:bertlarge-shaft-fixedw-comm\endcsname{11.75}
\expandafter\def\csname tauResult:bertlarge-shaft-lan\endcsname{41.19}
\expandafter\def\csname tauResult:bertlarge-shaft-wan\endcsname{95.86}
\expandafter\def\csname tauResult:bertlarge-shaft-weight-share\endcsname{$17.4\%$}
\expandafter\def\csname tauResult:bertlarge-sigma-comm\endcsname{46.77}
\expandafter\def\csname tauResult:bertlarge-sigma-keygen-time\endcsname{9.82}
\expandafter\def\csname tauResult:bertlarge-sigma-lan-lower-bound\endcsname{112.53}
\expandafter\def\csname tauResult:bertlarge-tau-comm\endcsname{3.43}
\expandafter\def\csname tauResult:bertlarge-tau-fixedw-comm\endcsname{1.26}
\expandafter\def\csname tauResult:bertlarge-tau-lan\endcsname{11.39}
\expandafter\def\csname tauResult:bertlarge-tau-wan\endcsname{26.77}
\expandafter\def\csname tauResult:bertlarge-tau-weight-share\endcsname{$63.3\%$}
\expandafter\def\csname tauResult:bertlarge-wan-speedup-vs-shaft\endcsname{$3.58\times$}
\expandafter\def\csname tauResult:bertlarge-weight-elements\endcsname{332{,}734{,}464}
\expandafter\def\csname tauResult:conclusion-accuracy-change\endcsname{$0.46$ percentage points}
\expandafter\def\csname tauResult:conclusion-shaft-communication\endcsname{$2.31$--$4.33\times$}
\expandafter\def\csname tauResult:conclusion-shaft-latency\endcsname{$2.51$--$4.02\times$}
\expandafter\def\csname tauResult:contribution-shaft-communication\endcsname{$2.31$--$4.33\times$}
\expandafter\def\csname tauResult:contribution-shaft-latency\endcsname{$2.51$--$4.02\times$}
\expandafter\def\csname tauResult:contribution-softmax-communication\endcsname{$16.43\times$}
\expandafter\def\csname tauResult:e2e-fixedw-shaft-communication\endcsname{$8.77$--$10.53\times$}
\expandafter\def\csname tauResult:e2e-shaft-communication\endcsname{$2.31$--$4.33\times$}
\expandafter\def\csname tauResult:e2e-shaft-lan\endcsname{$2.90$--$4.02\times$}
\expandafter\def\csname tauResult:e2e-shaft-wan\endcsname{$2.51$--$3.58\times$}
\expandafter\def\csname tauResult:e2e-sigma-communication-reduction\endcsname{$5.60$--$14.35\times$}
\expandafter\def\csname tauResult:e2e-sigma-lan-speedup\endcsname{$4.45$--$9.88\times$}
\expandafter\def\csname tauResult:fixedw-shaft-weight-share\endcsname{$15.4$--$41.9\%$}
\expandafter\def\csname tauResult:fixedw-tau-weight-share\endcsname{$58.2$--$84.7\%$}
\expandafter\def\csname tauResult:gelu-3072-comm-reduction-vs-shaft\endcsname{$17.98\times$}
\expandafter\def\csname tauResult:gelu-3072-shaft-comm\endcsname{177.00}
\expandafter\def\csname tauResult:gelu-3072-shaft-rounds\endcsname{19}
\expandafter\def\csname tauResult:gelu-3072-shaft-time\endcsname{0.143}
\expandafter\def\csname tauResult:gelu-3072-tau-comm\endcsname{9.84}
\expandafter\def\csname tauResult:gelu-3072-tau-rounds\endcsname{7}
\expandafter\def\csname tauResult:gelu-3072-tau-time\endcsname{0.022}
\expandafter\def\csname tauResult:gelu-3072-time-speedup-vs-shaft\endcsname{$6.50\times$}
\expandafter\def\csname tauResult:gelu-4096-comm-reduction-vs-shaft\endcsname{$17.98\times$}
\expandafter\def\csname tauResult:gelu-4096-shaft-comm\endcsname{236.00}
\expandafter\def\csname tauResult:gelu-4096-shaft-rounds\endcsname{19}
\expandafter\def\csname tauResult:gelu-4096-shaft-time\endcsname{0.166}
\expandafter\def\csname tauResult:gelu-4096-tau-comm\endcsname{13.12}
\expandafter\def\csname tauResult:gelu-4096-tau-rounds\endcsname{7}
\expandafter\def\csname tauResult:gelu-4096-tau-time\endcsname{0.027}
\expandafter\def\csname tauResult:gelu-4096-time-speedup-vs-shaft\endcsname{$6.05\times$}
\expandafter\def\csname tauResult:gelu-latency-vs-shaft\endcsname{$6.05$--$6.50\times$ faster}
\expandafter\def\csname tauResult:gpt128-2pc-and-shaft\endcsname{$2.28\times10^{10}$}
\expandafter\def\csname tauResult:gpt128-2pc-and-sigma\endcsname{$7.23\times10^{12}$}
\expandafter\def\csname tauResult:gpt128-2pc-and-tau\endcsname{$4.40\times10^{9}$}
\expandafter\def\csname tauResult:gpt128-breakdown-online-comm\endcsname{1.41}
\expandafter\def\csname tauResult:gpt128-breakdown-online-time\endcsname{0.44}
\expandafter\def\csname tauResult:gpt128-breakdown-prep-comm\endcsname{0.07}
\expandafter\def\csname tauResult:gpt128-breakdown-prep-time\endcsname{0.88}
\expandafter\def\csname tauResult:gpt128-breakdown-storage\endcsname{3.80}
\expandafter\def\csname tauResult:gpt128-breakdown-tcomp\endcsname{1.32}
\expandafter\def\csname tauResult:gpt128-comm-reduction-vs-shaft\endcsname{$3.81\times$}
\expandafter\def\csname tauResult:gpt128-comm-reduction-vs-sigma\endcsname{$9.95\times$}
\expandafter\def\csname tauResult:gpt128-fixedw-comm-reduction-vs-shaft\endcsname{$10.53\times$}
\expandafter\def\csname tauResult:gpt128-lan-speedup-vs-shaft\endcsname{$4.02\times$}
\expandafter\def\csname tauResult:gpt128-lan-speedup-vs-sigma\endcsname{$7.71\times$}
\expandafter\def\csname tauResult:gpt128-shaft-comm\endcsname{5.63}
\expandafter\def\csname tauResult:gpt128-shaft-fixedw-comm\endcsname{4.43}
\expandafter\def\csname tauResult:gpt128-shaft-lan\endcsname{18.53}
\expandafter\def\csname tauResult:gpt128-shaft-wan\endcsname{41.17}
\expandafter\def\csname tauResult:gpt128-shaft-weight-share\endcsname{$21.4\%$}
\expandafter\def\csname tauResult:gpt128-sigma-comm\endcsname{14.70}
\expandafter\def\csname tauResult:gpt128-sigma-keygen-time\endcsname{2.98}
\expandafter\def\csname tauResult:gpt128-sigma-lan-lower-bound\endcsname{35.54}
\expandafter\def\csname tauResult:gpt128-tau-comm\endcsname{1.48}
\expandafter\def\csname tauResult:gpt128-tau-fixedw-comm\endcsname{0.420}
\expandafter\def\csname tauResult:gpt128-tau-lan\endcsname{4.61}
\expandafter\def\csname tauResult:gpt128-tau-wan\endcsname{11.54}
\expandafter\def\csname tauResult:gpt128-tau-weight-share\endcsname{$71.5\%$}
\expandafter\def\csname tauResult:gpt128-wan-speedup-vs-shaft\endcsname{$3.57\times$}
\expandafter\def\csname tauResult:gpt128-weight-elements\endcsname{162{,}129{,}408}
\expandafter\def\csname tauResult:gpt64-2pc-and-shaft\endcsname{$9.12\times10^{9}$}
\expandafter\def\csname tauResult:gpt64-2pc-and-sigma\endcsname{$3.27\times10^{12}$}
\expandafter\def\csname tauResult:gpt64-2pc-and-tau\endcsname{$1.79\times10^{9}$}
\expandafter\def\csname tauResult:gpt64-breakdown-online-comm\endcsname{1.22}
\expandafter\def\csname tauResult:gpt64-breakdown-online-time\endcsname{0.43}
\expandafter\def\csname tauResult:gpt64-breakdown-prep-comm\endcsname{0.03}
\expandafter\def\csname tauResult:gpt64-breakdown-prep-time\endcsname{0.82}
\expandafter\def\csname tauResult:gpt64-breakdown-storage\endcsname{2.15}
\expandafter\def\csname tauResult:gpt64-breakdown-tcomp\endcsname{1.25}
\expandafter\def\csname tauResult:gpt64-comm-reduction-vs-shaft\endcsname{$2.31\times$}
\expandafter\def\csname tauResult:gpt64-comm-reduction-vs-sigma\endcsname{$5.60\times$}
\expandafter\def\csname tauResult:gpt64-fixedw-comm-reduction-vs-shaft\endcsname{$8.77\times$}
\expandafter\def\csname tauResult:gpt64-lan-speedup-vs-shaft\endcsname{$2.90\times$}
\expandafter\def\csname tauResult:gpt64-lan-speedup-vs-sigma\endcsname{$4.45\times$}
\expandafter\def\csname tauResult:gpt64-shaft-comm\endcsname{2.88}
\expandafter\def\csname tauResult:gpt64-shaft-fixedw-comm\endcsname{1.67}
\expandafter\def\csname tauResult:gpt64-shaft-lan\endcsname{11.84}
\expandafter\def\csname tauResult:gpt64-shaft-wan\endcsname{25.88}
\expandafter\def\csname tauResult:gpt64-shaft-weight-share\endcsname{$41.9\%$}
\expandafter\def\csname tauResult:gpt64-sigma-comm\endcsname{6.99}
\expandafter\def\csname tauResult:gpt64-sigma-keygen-time\endcsname{2.25}
\expandafter\def\csname tauResult:gpt64-sigma-lan-lower-bound\endcsname{18.18}
\expandafter\def\csname tauResult:gpt64-storage-share-gelu\endcsname{$29\%$}
\expandafter\def\csname tauResult:gpt64-storage-share-layernorm\endcsname{$3\%$}
\expandafter\def\csname tauResult:gpt64-storage-share-matmul\endcsname{$54\%$}
\expandafter\def\csname tauResult:gpt64-storage-share-softmax\endcsname{$14\%$}
\expandafter\def\csname tauResult:gpt64-tau-comm\endcsname{1.25}
\expandafter\def\csname tauResult:gpt64-tau-fixedw-comm\endcsname{0.191}
\expandafter\def\csname tauResult:gpt64-tau-lan\endcsname{4.08}
\expandafter\def\csname tauResult:gpt64-tau-wan\endcsname{10.30}
\expandafter\def\csname tauResult:gpt64-tau-weight-share\endcsname{$84.7\%$}
\expandafter\def\csname tauResult:gpt64-wan-speedup-vs-shaft\endcsname{$2.51\times$}
\expandafter\def\csname tauResult:gpt64-weight-elements\endcsname{162{,}129{,}408}
\expandafter\def\csname tauResult:hybrid-bertbase-tau-comm\endcsname{2.59}
\expandafter\def\csname tauResult:hybrid-bertbase-tau-time\endcsname{22.53}
\expandafter\def\csname tauResult:hybrid-bertbase-time-speedup-vs-fastest-prior\endcsname{$6.66\times$}
\expandafter\def\csname tauResult:hybrid-bertlarge-tau-comm\endcsname{7.36}
\expandafter\def\csname tauResult:hybrid-bertlarge-tau-time\endcsname{63.18}
\expandafter\def\csname tauResult:hybrid-bertlarge-time-speedup-vs-fastest-prior\endcsname{$6.27\times$}
\expandafter\def\csname tauResult:hybrid-communication\endcsname{$1.07$--$1.79\times$ higher in two comparisons and $1.06$--$24.53\times$ lower in the other seven}
\expandafter\def\csname tauResult:hybrid-gpt64-tau-comm\endcsname{2.68}
\expandafter\def\csname tauResult:hybrid-gpt64-tau-time\endcsname{22.89}
\expandafter\def\csname tauResult:hybrid-gpt64-time-speedup-vs-fastest-prior\endcsname{$5.24\times$}
\expandafter\def\csname tauResult:hybrid-latency\endcsname{$5.24$--$41.60\times$}
\expandafter\def\csname tauResult:ln-768-tau-comm\endcsname{1.91}
\expandafter\def\csname tauResult:ln-768-tau-rounds\endcsname{15}
\expandafter\def\csname tauResult:ln-768-tau-time\endcsname{0.050}
\expandafter\def\csname tauResult:nonlinear-communication-reduction\endcsname{$17.98\times$}
\expandafter\def\csname tauResult:robust-16to24-count\endcsname{258}
\expandafter\def\csname tauResult:robust-16to24-shaft-argmax\endcsname{$0.996$}
\expandafter\def\csname tauResult:robust-16to24-shaft-l1\endcsname{$0.513$}
\expandafter\def\csname tauResult:robust-16to24-tau-argmax\endcsname{$0.996$}
\expandafter\def\csname tauResult:robust-16to24-tau-l1\endcsname{$0.039$}
\expandafter\def\csname tauResult:robust-24to48-count\endcsname{107}
\expandafter\def\csname tauResult:robust-24to48-shaft-argmax\endcsname{$0.981$}
\expandafter\def\csname tauResult:robust-24to48-shaft-l1\endcsname{$0.907$}
\expandafter\def\csname tauResult:robust-24to48-tau-argmax\endcsname{$0.991$}
\expandafter\def\csname tauResult:robust-24to48-tau-l1\endcsname{$0.037$}
\expandafter\def\csname tauResult:robust-8to16-count\endcsname{942}
\expandafter\def\csname tauResult:robust-8to16-shaft-argmax\endcsname{$0.999$}
\expandafter\def\csname tauResult:robust-8to16-shaft-l1\endcsname{$0.259$}
\expandafter\def\csname tauResult:robust-8to16-tau-argmax\endcsname{$0.997$}
\expandafter\def\csname tauResult:robust-8to16-tau-l1\endcsname{$0.040$}
\expandafter\def\csname tauResult:robust-all-count\endcsname{2,000}
\expandafter\def\csname tauResult:robust-all-shaft-argmax\endcsname{$0.994$}
\expandafter\def\csname tauResult:robust-all-shaft-l1\endcsname{$0.281$}
\expandafter\def\csname tauResult:robust-all-tau-argmax\endcsname{$0.996$}
\expandafter\def\csname tauResult:robust-all-tau-l1\endcsname{$0.039$}
\expandafter\def\csname tauResult:robust-bert-l1-reduction\endcsname{$2.11\times$}
\expandafter\def\csname tauResult:robust-gpt-l1-reduction\endcsname{$7.29\times$}
\expandafter\def\csname tauResult:robust-gt48-count\endcsname{20}
\expandafter\def\csname tauResult:robust-gt48-shaft-argmax\endcsname{$0.700$}
\expandafter\def\csname tauResult:robust-gt48-shaft-l1\endcsname{$1.045$}
\expandafter\def\csname tauResult:robust-gt48-tau-argmax\endcsname{$1.000$}
\expandafter\def\csname tauResult:robust-gt48-tau-l1\endcsname{$0.034$}
\expandafter\def\csname tauResult:robust-le8-count\endcsname{673}
\expandafter\def\csname tauResult:robust-le8-shaft-argmax\endcsname{$0.996$}
\expandafter\def\csname tauResult:robust-le8-shaft-l1\endcsname{$0.100$}
\expandafter\def\csname tauResult:robust-le8-tau-argmax\endcsname{$0.994$}
\expandafter\def\csname tauResult:robust-le8-tau-l1\endcsname{$0.037$}
\expandafter\def\csname tauResult:softmax-128-comm-reduction-vs-shaft\endcsname{$16.43\times$}
\expandafter\def\csname tauResult:softmax-128-shaft-comm\endcsname{0.119}
\expandafter\def\csname tauResult:softmax-128-shaft-rounds\endcsname{41}
\expandafter\def\csname tauResult:softmax-128-shaft-time\endcsname{0.111}
\expandafter\def\csname tauResult:softmax-128-tau-comm\endcsname{0.007}
\expandafter\def\csname tauResult:softmax-128-tau-rounds\endcsname{20}
\expandafter\def\csname tauResult:softmax-128-tau-time\endcsname{0.051}
\expandafter\def\csname tauResult:softmax-128-time-speedup-vs-shaft\endcsname{$2.16\times$}
\expandafter\def\csname tauResult:softmax-communication-reduction\endcsname{$16.43\times$}
\expandafter\def\csname tauResult:softmax-input-high\endcsname{$384$}
\expandafter\def\csname tauResult:softmax-input-low\endcsname{$-640$}
\expandafter\def\csname tauResult:softmax-input-ring-bits\endcsname{22}
\expandafter\def\csname tauResult:softmax-latency-vs-shaft\endcsname{$2.16\times$ faster}
\expandafter\def\csname tauResult:softmax-round-reduction-vs-shaft\endcsname{$51\%$}
\expandafter\def\csname tauResult:softmax-rounds\endcsname{20}
\expandafter\def\csname tauResult:softmax-window-high\endcsname{$128$}
\expandafter\def\csname tauResult:softmax-window-low\endcsname{$-128$}
\expandafter\def\csname tauResult:tau-2pc-and-triples\endcsname{$2\times10^{9}$}
\expandafter\def\csname tauResult:matched-efficiency-complete\endcsname{complete}
\expandafter\def\csname tauResult:fixed-point-accuracy-audit-complete\endcsname{complete}

\newcommand{\resultvalue}[1]{%
  \ifcsname tauResult:#1\endcsname
    \csname tauResult:#1\endcsname
  \else
    \PackageError{tau-paper}{Missing result '#1'}{Check generated_results.tex.}%
  \fi
}
\usetikzlibrary{arrows.meta,positioning,calc,decorations.pathreplacing}

\newcommand{\Z}[1]{\mathbb{Z}_{2^{#1}}}
\newcommand{\R}{\mathbb{R}}

\newcommand{\set}[1]{\left\{#1\right\}}

\newcommand{\ceil}[1]{\left\lceil #1 \right\rceil}
\newcommand{\floor}[1]{\left\lfloor #1 \right\rfloor}
\newcommand{\sh}[2]{\left[#1\right]_{#2}}
\newcommand{\ABB}{\ensuremath{\mathcal{F}_{\mathrm{ABB}}}\xspace}
\newcommand{\Fix}{\ensuremath{\mathsf{Fix}}\xspace}
\newcommand{\LT}{\ensuremath{\mathsf{LT}}\xspace}
\newcommand{\LTZ}{\ensuremath{\mathsf{LTZ}}\xspace}
\newcommand{\TR}{\ensuremath{\mathsf{TR}}\xspace}
\newcommand{\Trunc}{\ensuremath{\mathsf{Trunc}}\xspace}
\newcommand{\BtwoA}{\ensuremath{\mathsf{B2A}}\xspace}
\newcommand{\IntervalSelect}{\ensuremath{\mathsf{IntervalSelect}}\xspace}
\newcommand{\PointSelect}{\ensuremath{\mathsf{PointSelect}}\xspace}

\newcommand{\RadixSoftmax}{\ensuremath{\mathsf{RadixSoftmax}}\xspace}
\newcommand{\LayerNormP}{\ensuremath{\mathsf{LayerNorm}}\xspace}

\newcommand{\msb}{\ensuremath{\mathsf{msb}}\xspace}
\newcommand{\Sign}{\ensuremath{\mathsf{Sign}}\xspace}

\newcommand{\PrepSubsetProds}{\ensuremath{\mathsf{PrepSubsetProds}}\xspace}
\newcommand{\PrepPoint}{\ensuremath{\mathsf{PrepPoint}}\xspace}
\newcommand{\SubsetProdsToPoint}{\ensuremath{\mathsf{SubsetProdsToPoint}}\xspace}
\newcommand{\BoolLT}{\ensuremath{\mathsf{BoolLT}}\xspace}
\newcommand{\sys}{our framework\xspace}

\newcounter{protocolctr}[section]
\renewcommand{\theprotocolctr}{\thesection.\arabic{protocolctr}}
\newenvironment{protocolspec}[1][]{%
  \Needspace{6\baselineskip}%
  \refstepcounter{protocolctr}%
  \begin{protocolbox}[title after break={Protocol \theprotocolctr\ (continued)},#1]{Protocol \theprotocolctr}%
  \begin{description}[leftmargin=1.2em,style=unboxed,font=\normalfont\itshape,itemsep=2pt,topsep=2pt,parsep=0pt]
}{%
  \end{description}
  \end{protocolbox}
}

\newenvironment{wideprotocolfloat}[1][]{%
  \begin{table*}[!t]
  \centering
  \refstepcounter{protocolctr}%
  \begin{protocolbox}[width=\dimexpr\textwidth-2.2pt\relax,fontupper=\normalsize,#1]{Protocol \theprotocolctr}%
  \begin{description}[leftmargin=1.2em,style=unboxed,font=\normalfont\itshape,itemsep=2pt,topsep=2pt,parsep=0pt]
}{%
  \end{description}
  \end{protocolbox}
  \end{table*}
}
\newenvironment{twocolumnprotocol}[1][]{%
  \begin{table*}[!tp]
  \refstepcounter{protocolctr}%
  \begin{protocolbox}[breakable=false,width=\dimexpr\textwidth-2.2pt\relax,#1]{Protocol \theprotocolctr}%
  \setlength{\multicolsep}{0pt}%
  \begin{multicols}{2}
  \begin{description}[leftmargin=1.2em,style=unboxed,font=\normalfont\itshape,itemsep=2pt,topsep=2pt,parsep=0pt]
}{%
  \end{description}
  \end{multicols}
  \end{protocolbox}
  \end{table*}
}
\tcbset{%
  protocol continues/.style={%
    bottomrule=0pt,
    overlay={%
      \draw[draw=black!45,densely dashed,line width=0.4pt]
        (frame.south west)--(frame.south east);%
    },
  },
}
\newtcolorbox{protocolbox}[2][]{%
  enhanced,
  breakable,
  colback=white,
  colframe=black,
  boxrule=0.9pt,
  arc=0pt,
  width=\linewidth,
  leftright skip=1.1pt,
  enlarge top by=1.1pt,
  enlarge bottom by=1.1pt,
  boxsep=1pt,
  left=4pt,
  right=4pt,
  top=6pt,
  bottom=3pt,
  title={#2},
  fonttitle=\bfseries\normalsize,
  fontupper=\normalsize,
  coltitle=black,
  colbacktitle=white,
  before skip=4pt plus 1pt minus 1pt,
  after skip=4pt plus 1pt minus 1pt,
  attach boxed title to top left={xshift=6pt,yshift=-1.5mm},
  boxed title style={
    colback=white,
    colframe=black,
    boxrule=0.9pt,
    arc=0pt,
    top=2pt,
    bottom=2pt,
    left=5pt,
    right=5pt
  },
  toptitle=0.5pt,
  overlay first={%
    \draw[draw=black!45,densely dashed,line width=0.4pt]
      (frame.south west)--(frame.south east);%
  },
  overlay middle={%
    \draw[draw=black!45,densely dashed,line width=0.4pt]
      (frame.south west)--(frame.south east);%
  },
  #1
}

\begin{document}
\raggedbottom

\title[TAU: Fast Secure Transformer Inference]{\texorpdfstring{TAU: Fast Secure Transformer Inference \changed{\mbox{Using Only Generic MPC Correlations}}}{TAU: Fast Secure Transformer Inference Using Only Generic MPC Correlations}}

\author{Guy Zyskind}
\email{guyzyskind@miami.edu}
\affiliation{%
  \institution{University of Miami}
  \city{Coral Gables}
  \state{Florida}
  \country{USA}}

\begin{abstract}
Transformers are central to modern AI, but secure inference over private inputs
and proprietary models remains expensive. In arithmetic MPC, nonlinear layers
are a major bottleneck. Existing approaches either use function secret
sharing (FSS), which obtains low online latency from function-specific dealer
keys, or plain secret sharing, which relies on generic MPC correlations but
incurs higher nonlinear costs.

In this work, we present TAU, a secure transformer inference \changed{framework in plain
secret sharing. At its core sits \IntervalSelect, which compares one secret
with $n$ public thresholds by reusing one set of small digit-by-digit lookup tables
built using only} generic, input-independent MPC correlations.
\changed{From \IntervalSelect, we construct a GeLU protocol
that uses \resultvalue{nonlinear-communication-reduction} less communication than
the state of the art in plain secret sharing (SHAFT, NDSS 2025).
It is also \resultvalue{gelu-latency-vs-shaft}, with
\resultvalue{gelu-3072-tau-rounds} rounds instead of \resultvalue{gelu-3072-shaft-rounds}.}

\changed{A second core contribution is} \RadixSoftmax, which improves on the same baseline's
constant-round secure Softmax protocol. At length $128$, it uses
\updatedresult{softmax-round-reduction-vs-shaft} fewer rounds and
\updatedresult{abstract-softmax-communication} less communication while
maintaining substantially higher accuracy as the logit range widens.

TAU achieves state-of-the-art performance for secure inference
over complete transformers. On GPT-2 and BERT, it evaluates unmodified
pretrained models while preserving their task accuracy. Compared with SHAFT,
TAU reduces total latency by
\updatedresult{abstract-shaft-lan} on LAN and \updatedresult{abstract-shaft-wan} on WAN,
and communication by \updatedresult{abstract-shaft-communication}.
\changed{With fixed model weights, this reduction grows to
\updatedresult{e2e-fixedw-shaft-communication} per query.} Compared with
Sigma (PoPETs 2024), TAU is \updatedresult{e2e-sigma-lan-speedup} faster and
uses \updatedresult{e2e-sigma-communication-reduction} less communication.
\changed{On Gemma~4 E4B, a next-token query at length $64$ with fixed weights
takes $31.59$~s on LAN and sends at most $3.01$~GiB per party.}
\end{abstract}



\maketitle

\section{Introduction}
Transformers underpin modern AI, from language understanding to generative
models~\cite{vaswani2017attention,devlin2019bert,radford2019language}. Their
deployment increasingly involves sensitive data and proprietary models. Secure
inference lets a client and model provider evaluate a complete model while
keeping the input and model private using secure multi-party computation (MPC) techniques. However, transformer-scale inference remains
costly~\cite{iron2022,sigma2024,shaft2025,blb2025}.

Transformer inference combines linear and nonlinear operations. While
arithmetic secret sharing handles linear layers efficiently, nonlinear
operations remain a major bottleneck. Several systems address this bottleneck
with function secret sharing (FSS), obtaining low online latency from
dealer-generated, function-specific keys~\cite{sigma2024,orca}. This setup
requires the dealer not to collude with the computing parties, and transmitting
the keys adds substantial cost. Plain secret-sharing systems instead use
generic MPC correlations and avoid function-specific keys~\cite{shaft2025,crypten}.
SHAFT shows that this approach can achieve lower total inference time once FSS
key transmission is included, although FSS retains an online advantage.

TAU speeds up complete transformer inference by reducing the cost of nonlinear evaluation within plain secret sharing.
\changed{We redesign GeLU, normalization, and the reciprocal step of
Softmax around interval selection.
Our \IntervalSelect} \changed{compares one secret
with $n$ public thresholds in the same number of rounds as a single comparison}\changed{,
with only three bits of online communication per additional threshold in the
two-digit protocol}.
Like FSS, TAU moves
much of the work before inference. Unlike FSS, it constructs the required
selection tables from generic input-independent MPC correlations rather than
function-specific keys. \changed{For example, our} \changed{GeLU protocol is \updatedresult{gelu-latency-vs-shaft} than SHAFT's
and uses \updatedresult{nonlinear-communication-reduction} less communication}.

\changed{In attention, finding a Softmax row maximum with a comparison tree takes
$O(\log m)$ communication rounds for a context of length $m$~\cite{sigma2024}.
SHAFT's constant-round alternative clips the logits~\cite{shaft2025}, and its
error grows with their spread in our GPT-2 tests (\Cref{sec:eval-radix-robustness}).
Instead, our approach, which we call \RadixSoftmax,} \changed{turns Softmax stabilization into a
counting problem. It uses the number of logits that reach each public threshold
to choose a shift in constant rounds without computing the row maximum}.
Compared with SHAFT, \RadixSoftmax sends far less data in fewer rounds
and computes GPT-2 and BERT attention weights with lower average error.

Overall, TAU achieves state-of-the-art performance for secure transformer
inference while retaining a central benefit of FSS: most cryptographic work
can occur before a query arrives.

\Needspace{4\baselineskip}
\paragraph{Our contributions}
\begin{itemize}[leftmargin=*]
  \item We present TAU, a secure transformer inference system built from
  generic MPC correlations. TAU moves most cryptographic work before a query
  arrives without requiring function-specific keys.

  \item We develop \changed{\IntervalSelect, which
reuses small digit-by-digit lookup tables to evaluate} many public thresholds
together, \changed{opening the masked input only once.}
\changed{We save space and bandwidth by using only as many bits as each lookup
needs, down to one bit per entry.}
\changed{The same construction also improves protocols for
truncation and comparison, two operations used throughout TAU and of independent interest in MPC}.

  \item We use \changed{\IntervalSelect} to design secure protocols for GeLU and LayerNorm/RMSNorm.
\changed{Our GeLU protocol uses
\updatedresult{nonlinear-communication-reduction} less communication than SHAFT's state-of-the-art protocol.
It is \updatedresult{gelu-latency-vs-shaft}, with
\resultvalue{gelu-3072-tau-rounds} rounds instead of
\resultvalue{gelu-3072-shaft-rounds}.}

  \item We introduce \RadixSoftmax, \changed{a} constant-round secure Softmax protocol
\changed{that selects the stabilizing shift using threshold counts. At length $128$, it}
reduces rounds by \updatedresult{softmax-round-reduction-vs-shaft} and communication
by \updatedresult{contribution-softmax-communication} relative to SHAFT\changed{.
Its mean row-$L_1$ error is lower in every GPT-2 logit-spread range we tested
(\Cref{tab:eval-radix-robustness}).}

  \item We evaluate secure inference over GPT-2 and BERT with
unmodified pretrained models.
\changed{TAU preserves their task accuracy across $21{,}396$ two-party queries.
Compared with} SHAFT, TAU reduces \changed{total} latency by \changed{\updatedresult{e2e-shaft-lan} on LAN
and \updatedresult{e2e-shaft-wan} on WAN,} and communication by
\updatedresult{contribution-shaft-communication}. \changed{With fixed model weights,
TAU reduces communication by \updatedresult{e2e-fixedw-shaft-communication} relative to SHAFT.}
Compared with Sigma\changed{, the best FSS-based solution}, TAU is
\updatedresult{e2e-sigma-lan-speedup} faster on LAN and uses
\updatedresult{e2e-sigma-communication-reduction} less communication\changed{.
On a larger and more modern model (Gemma~4 E4B), a next-token query at length $64$ with fixed weights
takes $31.59$~s under LAN and sends at most $3.01$~GiB per party}.

\end{itemize}

\section{Preliminaries}
\subsection{Notation and Arithmetic Model}
For a positive integer $n$, let $[n]=\set{0,1,\dots,n-1}$. For a power-of-two modulus $2^k$, write $\Z{k}$ for the ring of integers modulo $2^k$. We write a secret-shared or ABB-stored value as $\sh{x}{k}$; its logical value lies in $\Z{k}$ regardless of the concrete secret-sharing scheme. \changed{For $k=1$, $\sh{x}{1}$ is an XOR-shared bit, and secure multiplication is AND.}

We state the protocols against an arithmetic black box $\ABB$ over
$\Z{k}$.  It supports affine operations on
shared values, secure multiplication, correlated sharings of a random bit in
the requested arithmetic rings, openings, and
\BtwoA. Our evaluated two-party instantiation uses additive secret sharing.

For fixed-point arithmetic, we represent a real value $x \in \R$ at
precision $Q_f$ as
\[
\Fix_{k,f}(x)=\floor{2^f x}\bmod 2^k.
\]
We use two's-complement interpretation when reading signed values from $\Z{k}$.
The notation $Q_f$ means that a fixed-point value has $f$ fractional
bits. Unless otherwise stated,
we use $f=12$ fractional bits throughout\footnote{A protocol may
temporarily change the logical precision, but any nonlinear block must return
to the model precision.}.

\subsection{Threat Model}
TAU targets a semi-honest, static security model, with preprocessing that is independent of the online inputs. We consider two parties: a client with a private prompt and a server with a private model. As in previous works~\cite{shaft2025,crypten}, the parties obtain standard input-independent correlations from a semi-honest provider or from two-party preprocessing (e.g., using OT or HE~\cite{mascot2016,mpspdz2020}). TAU derives its shifted tables, subset products, and point vectors from these correlations and uses no function-specific keys.

\subsection{Masked Tables}
\label{sec:masked-tables}

\begin{paperchanges}
For a public function $F$ on $\Z{a}$ and a secret uniform mask $r\in\Z{a}$,
the parties hold shares of the \emph{masked table}
\[
T[v]=F(v-r \bmod 2^a),\qquad v\in[2^a].
\]
To evaluate $F$ on a shared value $x$, they open $v=x+r\bmod 2^a$ and read
the shared entry $T[v]=F(x)$. The opened value is uniform because $r$ is
uniform and independent of $x$. The parties prepare every table from shared
random bits and secure multiplications
(\Cref{app:preprocessed-gate-details}).

We use two tables from~\cite{thresholdfhe2025}. The \emph{\Sign table} of a
$b$-bit mask digit $r_i$ and the \emph{\LTZ table} on $c$ bits under a fresh
mask $\rho\in\Z{c}$ are
\begin{align*}
S_i[v]&=\Sign(v-r_i), & v&\in[2^b],\\
L_\rho[v]&=\LTZ_c(v-\rho), & v&\in[2^c].
\end{align*}
Here $\Sign(y)\in\{-1,0,1\}$ is the sign of the integer $y$, and
$\LTZ_c(y)=1[y\bmod 2^c\ge 2^{c-1}]$ is the sign bit of $y$ in $c$-bit two's
complement. The next lemma reduces a comparison of two long values to these
two tables.

\begin{lemma}[Sign of weighted signs~\cite{thresholdfhe2025}]
\label[lemma]{lem:sign-of-signs}
Let $a,r\in[2^{bd}]$ have base-$2^b$ digits $a_i$ and $r_i$ for $0\le i<d$.
Then
\[
\Sign(a-r)=\Sign\Bigl(\sum_{i=0}^{d-1}2^i\,\Sign(a_i-r_i)\Bigr),
\]
so that
\[
1[a<r]=\LTZ_{d+1}\Bigl(\sum_{i=0}^{d-1}2^i\,S_i[a_i]\Bigr).
\]
\end{lemma}

The highest digit in which $a$ and $r$ differ decides both signs, because the
lower terms of the sum add up to less than $2^i$ in absolute value. The sum
lies strictly between $-2^d$ and $2^d$, so $d+1$ bits hold it with its sign.

\paragraph{Point vectors}
The \emph{point vector} of a mask $r\in\Z{a}$ is $e_r=(1[u=r])_{u\in[2^a]}$.
The protocol $\PointSelect_{a,m}$ opens $z'=z+r\bmod 2^a$ for a shared value
$z$ and returns, from this one opening, the indicators
$\sh{\delta_u}{m}=\sh{e_r[z'-u\bmod 2^a]}{m}=\sh{1[z=u]}{m}$ for every
$u$~\cite{ishai2013power,hou2024faster}. A public table $G$ on $[2^a]$ is a
linear combination of these indicators,
$\sum_uG(u)\sh{\delta_u}{m}=\sh{G(z)}{m}$. The point vector plays the role
of a distributed point function~\cite{dpf2014,fss2015}. FSS systems obtain it
from function-specific
keys~\cite{boyle2021function,zyskind2024high,sigma2024,orca}, and here it
comes from generic correlations at a cost linear in the small domain
(\Cref{app:point-selection-details}).
\end{paperchanges}

\section{Overview}
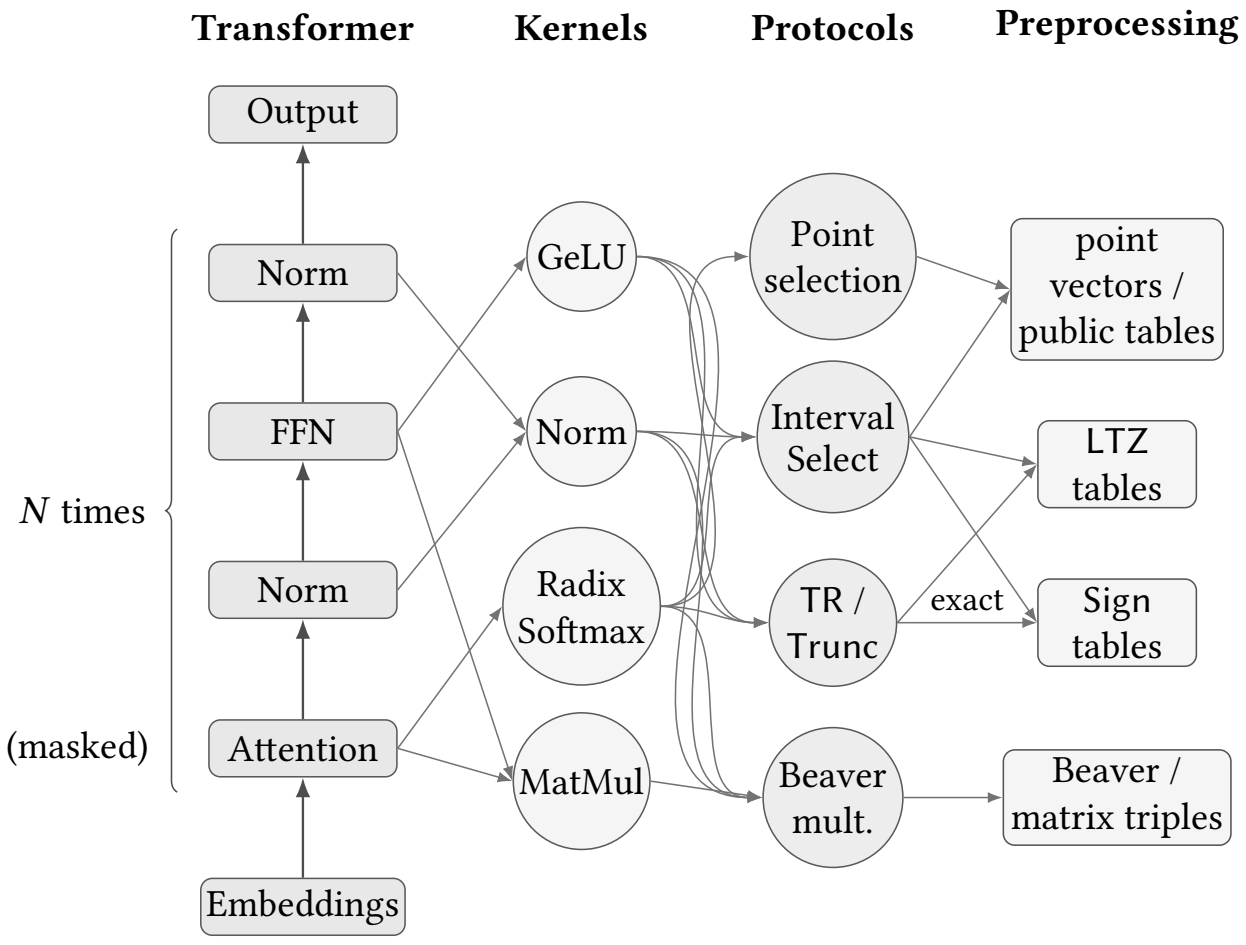
\begin{figure}[t]
  \centering
  \resizebox{0.98\columnwidth}{!}{%
  \begin{tikzpicture}[
    x=1cm,y=1cm,
    >=Latex,
    font=\large,
    flow/.style={-{Latex[length=1.8mm]}, semithick, draw=black!70},
    map/.style={-{Latex[length=1.35mm]}, thin, draw=black!55},
    ring/.style={circle, draw=black!65, fill=#1, minimum size=1.00cm, inner sep=1pt, align=center},
    prep/.style={rounded corners=3pt, draw=#1!65!black, fill=#1!8, minimum width=1.45cm, minimum height=0.58cm, inner sep=2pt, align=center},
    stack/.style={rounded corners=3pt, draw=black!65, fill=black!9, minimum width=1.72cm, minimum height=0.52cm, inner sep=1.5pt, align=center},
    braceanno/.style={font=\large, text=black, align=left},
    colhead/.style={font=\large\bfseries, text=black, align=center}
  ]
    \node[colhead] at (0,8.05) {Transformer};
    \node[colhead] at (2.55,8.05) {Kernels};
    \node[colhead] at (4.85,8.05) {Protocols};
    \node[colhead] at (7.45,8.05) {Preprocessing};

    \node[stack] (embed) at (0,0) {Embeddings};
    \node[stack] (attn) at (0,1.45) {Attention};
    \node[stack] (norma) at (0,2.9) {Norm};
    \node[stack] (ffn) at (0,4.35) {FFN};
    \node[stack] (normb) at (0,5.8) {Norm};
    \node[stack] (out) at (0,7.25) {Output};

    \foreach \a/\b in {embed/attn,attn/norma,norma/ffn,ffn/normb,normb/out} {
      \draw[flow] (\a) -- (\b);
    }

    \draw[decorate,decoration={brace,amplitude=3pt},black!70] (-1.15,1.05) -- (-1.15,6.2)
      node[midway,left=5pt,braceanno] {$N$ times};
    \node[braceanno, anchor=east] at (-1.3,1.45) {(masked)};

    \node[ring=black!4] (matmul) at (2.55,1.15) {MatMul};
    \node[ring=black!4] (softmax) at (2.55,2.75) {Radix\\Softmax};
    \node[ring=black!4] (midnorm) at (2.55,4.35) {Norm};
    \node[ring=black!4] (gelu) at (2.55,5.95) {GeLU};

    \draw[map] (attn.east) -- (matmul.west);
    \draw[map] (attn.east) -- (softmax.west);
    \draw[map] (norma.east) -- (midnorm.west);
    \draw[map] (normb.east) -- (midnorm.west);
    \draw[map] (ffn.east) -- (matmul.west);
    \draw[map] (ffn.east) -- (gelu.west);

    \node[ring=black!7] (mult) at (4.85,1.00) {Beaver\\mult.};
    \node[ring=black!7] (trunc) at (4.85,2.60) {$\TR$ /\\$\Trunc$};
    \node[ring=black!7] (interval) at (4.85,4.30) {Interval\\[-1pt]Select};
    \node[ring=black!7] (point) at (4.85,5.95) {Point\\selection};

    \node[prep=gray] (triples) at (7.45,1.00) {Beaver /\\matrix triples};
    \node[prep=gray] (sign) at (7.45,2.60) {$\Sign$\\tables};
    \node[prep=gray] (modltz) at (7.45,4.05) {$\LTZ$\\tables};
    \node[prep=gray] (pointtab) at (7.45,5.65) {point\\vectors /\\public tables};

    \draw[map] (matmul.east) -- (mult.west);

    \draw[map] (softmax.east) to[out=0,in=180] (trunc.west);
    \draw[map] (softmax.east) to[out=0,in=180] (interval.west);
    \draw[map] (softmax.east) to[out=0,in=180] (point.west);
    \draw[map] (softmax.east) to[out=0,in=180] (mult.west);

    \draw[map] (midnorm.east) to[out=0,in=180] (trunc.west);
    \draw[map] (midnorm.east) to[out=0,in=180] (interval.west);
    \draw[map] (midnorm.east) to[out=0,in=180] (mult.west);

    \draw[map] (gelu.east) to[out=0,in=180] (trunc.west);
    \draw[map] (gelu.east) to[out=0,in=180] (interval.west);
    \draw[map] (gelu.east) to[out=0,in=180] (mult.west);

    \draw[map] (mult.east) -- (triples.west);
    \draw[map] (trunc.east) -- node[midway,above,font=\normalsize] {exact} (sign.west);
    \draw[map] (trunc.east) -- (modltz.west);
    \draw[map] (interval.east) -- (sign.west);
    \draw[map] (interval.east) -- (modltz.west);
    \draw[map] (interval.east) -- (pointtab.west);
    \draw[map] (point.east) -- (pointtab.west);
  \end{tikzpicture}%
  }
  \caption{TAU schematic: transformer structure, high-level and low-level MPC protocols, and preprocessing material.}
  \Description{Four columns link transformer layers to kernels, MPC protocols, and preprocessing. GeLU, normalization, and RadixSoftmax connect to IntervalSelect. Other arrows show where truncation, point selection, and multiplication are used.}
  \label{fig:tau-overview}
\end{figure}

Figure~\ref{fig:tau-overview} summarizes \changed{the} protocol stack.\newline We
construct \changed{\IntervalSelect}
from simple $\ABB$ operations and standard input-independent preprocessing.

\changed{We use it in our} GeLU,
\changed{constant-round \RadixSoftmax}, and LayerNorm/RMSNorm \changed{protocols}, from which we construct a full secure-inference pipeline.

\paragraph{Security statement}
After the parties fix the public protocol parameters, \changed{\sys} defines a
fixed secure-inference arithmetic circuit over secret-shared values. The following theorem and any related auxiliary functionalities are defined and proven simulation-secure in \Cref{app:simulation-proofs}.

\begin{theorem}[Inference security]
\label{thm:tau-security-overview}
\changed{Given public parameters $pp$, the inference protocol realizes the ideal functionality
$\mathcal F_{\mathsf{Inf}}^{pp}$ in the static semi-honest $\ABB$-hybrid model.}
This functionality takes the
parties' private input shares of the model $W$ and query/input $x$, evaluates
the fixed-point inference circuit \changed{specified by $pp$}, and returns secret shares of the inference output.
\end{theorem}

\section{Interval Selection}
\label{sec:interval-selection}
Interval selection turns comparisons into a choice among public
pieces. Given ordered thresholds, it returns an indicator for the interval
that contains a secret value. For ordered public thresholds
\changed{$\tau_1<\cdots<\tau_n$} represented in $\Z{a}$, we write
\changed{$(\sh{\delta_j}{b})_{j=0}^{n}\leftarrow\IntervalSelect_{a\to b,n+1}(\sh{x}{a};\tau_1,\ldots,\tau_n)$} for the call
that returns in $\Z{b}$ the one-hot indicator of the interval containing
$x$. TAU uses this indicator to choose a table value,
scale, or low-degree polynomial without revealing the interval.

\subsection{\changed{Comparison under a Mask}}
\label{sec:masked-comparison}

\begin{paperchanges}
\begin{proposition}[Comparison under a mask]
\label[proposition]{prop:masked-comparison}
Let $x'=x+r\bmod 2^k$ for a mask $r\in\Z{k}$, and let $\tau$ be a public
threshold such that the difference $x-\tau$ does not wrap in $\Z{k}$. For the
public value $z=x'-\tau\bmod 2^k$,
\[
1[x<\tau]=\msb(z)\oplus\msb(r)\oplus
1\bigl[z\bmod 2^{k-1}<r\bmod 2^{k-1}\bigr].
\]
\end{proposition}

The last bit is the carry out of the low $k-1$ bits of $(x-\tau)+r$. It
compares a public value with a part of the mask, which is the setting of
\Cref{lem:sign-of-signs}. See \Cref{app:comparison-truncation-details} for the
proof.
\end{paperchanges}

\subsection{Interval Selection with Reused Digit-\Sign Tables}
\label{sec:interval-selection-protocol}

For a larger domain, a table of every interval choice is too large,
but TAU compares the same secret with many public thresholds.
\changed{TAU opens $x'=x+r\bmod 2^k$ once. For each threshold $\tau$, it reads one
\Sign table per digit of $(x'-\tau)\bmod 2^{k-1}$ (\Cref{lem:sign-of-signs}).}
Since only the threshold changes, TAU
reuses those digit-\Sign tables and prepares only the final small \changed{\LTZ}
comparison separately for each threshold.

\changed{Fix $n$ ordered public thresholds $\tau_j\in\Z{k}$ and a digit width $b$,
and let $d=\ceil{(k-1)/b}$. The parties prepare one mask $r\in\Z{k}$ with the
shared bit $\msb(r)$, and the \Sign tables $S_0,\dots,S_{d-1}$ of the
base-$2^b$ digits of $r\bmod 2^{k-1}$. They also prepare $n$ \LTZ tables
$L_{\rho_1},\dots,L_{\rho_n}$ on $d+1$ bits under fresh masks.}

TAU further reduces communication and storage by storing \changed{the final \LTZ table entries} in $\mathbb Z_2$ rather than the larger arithmetic ring. \changed{After the XORs in \Cref{prop:masked-comparison}, one \BtwoA invocation converts the shared bit to the target ring.} \changed{The digit-\Sign tables use $d+1$ bits per entry. Each \BtwoA lift opens one bit per threshold.}

\begin{paperchanges}
\begin{theorem}[Interval selection]
\label{thm:interval-selection}
Let $x'=x+r\bmod 2^k$. For each $j$, let $z_j=x'-\tau_j\bmod 2^k$, let
$z_{j,i}$ be the digits of $z_j\bmod 2^{k-1}$, and let
$y_j=\sum_{i=0}^{d-1}2^iS_i[z_{j,i}]$. If no difference $x-\tau_j$ wraps,
then for every $j$
\[
c_j=\msb(z_j)\oplus\msb(r)\oplus L_{\rho_j}[y_j+\rho_j]=1[x<\tau_j].
\]
The opened values $(x',y_1+\rho_1,\dots,y_n+\rho_n)$ are uniform for every
$x$.
\end{theorem}
\end{paperchanges}

\changed{Correctness follows from \Cref{prop:masked-comparison,lem:sign-of-signs}. The fresh masks $\rho_j$ hide the carry summaries $y_j$.}

\changed{Protocol~\ref{prot:interval-select} gives the full
\IntervalSelect construction. From the comparison bits $c_j$, it returns one
shared indicator per interval. Only the matching indicator is~$1$, so the
parties can locally select that interval's entry from any public table.}

\begin{table}[!htbp]
\begin{protocolspec}[breakable=false,coltitle=black]
\label{prot:interval-select}
\item[Protocol $\IntervalSelect_{\changed{k\to k',n+1}}(\sh{x}{k};\tau_1,\dots,\tau_n)$.]
\item[Public parameters.] \changed{Ordered thresholds $\tau_1<\cdots<\tau_n$ in
$\Z{k}$, a digit width $b$ with $d=\ceil{(k-1)/b}$, and an output ring
$\Z{k'}$.}
\item[Input.] \changed{One shared value $\sh{x}{k}$ such that no difference
$x-\tau_j$ wraps in $\Z{k}$.}
\item[Output.] \changed{Shared one-hot indicators
$\sh{\delta_0}{k'},\dots,\sh{\delta_n}{k'}$ of the intervals
\[
(-\infty,\tau_1),\ [\tau_1,\tau_2),\ \dots,\ [\tau_n,\infty).
\]}
\item[Preprocessing.] \changed{One uniform mask $\sh{r}{k}$ with the bit
$\sh{\msb(r)}{1}$, the \Sign tables $S_0,\dots,S_{d-1}$ of the digits of
$r\bmod 2^{k-1}$ with entries in $\Z{d+1}$, and $n$ \LTZ tables
$L_{\rho_1},\dots,L_{\rho_n}$ on $d+1$ bits under fresh masks, with entries
in $\mathbb Z_2$.}
\item[Protocol.]
\begin{enumerate}[leftmargin=*]
  \item Open the masked value once:
  \[
  x'=x+r \bmod 2^k.
  \]
  \item For each threshold $\tau_j$, in parallel:
  \begin{enumerate}[leftmargin=*]
    \item \changed{Set $z_j=x'-\tau_j \bmod 2^k$, with digits $z_{j,i}$ of
    $z_j\bmod 2^{k-1}$.}
    \item \changed{Read the \Sign tables locally:
    \[
    \sh{y_j}{d+1}=\sum_{i=0}^{d-1}2^i\,\sh{S_i[z_{j,i}]}{d+1}.
    \]}
    \item \changed{Open $v_j=y_j+\rho_j\bmod 2^{d+1}$ and read
    $\sh{u_j}{1}=\sh{L_{\rho_j}[v_j]}{1}$.}
    \item Form the comparison bit
    \[
    \changed{\sh{c_j}{k'}=\BtwoA_{k'}}\!\bigl(\msb(z_j)\oplus\sh{\msb(r)}{1}\oplus\sh{u_j}{1}\bigr).
    \]
  \end{enumerate}
  \item Convert the monotone comparison bits into one-hot interval indicators:
  \[
\begin{aligned}
  \sh{\delta_0}{\changed{k'}}&=\sh{c_1}{\changed{k'}},\\
  \sh{\delta_i}{\changed{k'}}&=\sh{c_{i+1}}{\changed{k'}}-\sh{c_i}{\changed{k'}}\quad\text{for }1\le i<\changed{n},\\
  \sh{\delta_{\changed{n}}}{\changed{k'}}&=1-\sh{c_{\changed{n}}}{\changed{k'}}.
\end{aligned}
  \]
\end{enumerate}
\item[Cost.] \changed{One opening of $k$ bits, $n$ openings of $d+1$ bits, and $n$
\BtwoA bits, in three rounds.}
\end{protocolspec}
\end{table}

Concretely, consider comparisons of the same secret $\sh{x}{k}$ with ordered public thresholds $\tau_1<\cdots<\tau_n$, and let $\ell=k-1$, $d=\ceil{\ell/b}$, and $c=d+1$. A naive batch prepares $n$ independent comparisons. If $P_{\Sign}(b,c)$ denotes the preprocessing cost of one digit-\Sign\ gate and $P_{\changed{\LTZ}}(c,\changed{1})$ the preprocessing cost of one shifted $\changed{\LTZ}_c$ gate with output ring $\Z{\changed{1}}$, then the naive and reused-table costs are
\[
\begin{aligned}
\mathsf{Prep}_{\mathrm{naive}}(n)
&=n\bigl(dP_{\Sign}(b,c)+P_{\changed{\LTZ}}(c,\changed{1})\bigr),\\
\mathsf{Prep}_{\mathrm{shared}}(n)
&=dP_{\Sign}(b,c)+nP_{\changed{\LTZ}}(c,\changed{1}),
\end{aligned}
\]
and the online opened-bit counts are
\[
\begin{aligned}
\mathsf{Open}_{\mathrm{naive}}(n)&=n(k+c+1),\\
\mathsf{Open}_{\mathrm{shared}}(n)&=k+n(c+1).
\end{aligned}
\]
Hence reusing the digit-\Sign tables saves $(n-1)dP_{\Sign}(b,c)$ of preprocessing and $(n-1)k$ opened bits. For example, when $\ell=19$, $k=20$, $b=4$, $d=5$, $c=6$, and $n=8$, naive comparison opens $8(20+6+1)=216$ bits and preprocesses $40$ digit-\Sign\ tables plus $8$ shifted $\changed{\LTZ}$ tables, whereas the reused-table variant opens only $20+8(6+1)=76$ bits and preprocesses just $5$ digit-\Sign\ tables plus the same $8$ shifted $\changed{\LTZ}$ tables. We defer the full proof to Appendix~\ref{app:interval-selection-details}.

\subsection{\changed{Boolean Interval Selection and Piecewise Evaluation}}
\label{sec:bool-compare}

\begin{paperchanges}
When we split the low $k-1$ bits into only one or two digits ($d\le2$), the
parties can replace the \Sign and \LTZ tables with tables of bits.
In the $13$-bit GeLU comparison, each party sends $60$ bits per input to
prepare the tables for the $8$- and $4$-bit digits (\Cref{app:cost-breakdown}).

\begin{corollary}[Few digits]
\label[corollary]{cor:few-digits}
Let $s_i=\Sign(a_i-r_i)$, and let $P_i[v]=\bigoplus_{u\le v}e_{r_i}[u]$ be
the prefix sums of the XOR-shared point vector of the digit $r_i$, so that
$1[s_i<0]=1\oplus P_i[a_i]$ and $1[s_i=0]=e_{r_i}[a_i]$ are local reads.
\begin{enumerate}[leftmargin=*]
  \item For $d=2$,
  \[
  \LTZ_3(2s_1+s_0)=1[s_1<0]\oplus\bigl(1[s_1=0]\wedge 1[s_0<0]\bigr).
  \]
  One AND per threshold computes the final sign, all tables hold bits, and a
  $w$-bit input with $n$ thresholds opens $w+3n$ bits.
  \item For $d=1$, the comparison $1[a<r_0]=1\oplus P_0[a]$ is a local read of
  the prefix sums.
\end{enumerate}
\end{corollary}

We write $\IntervalSelect^{\mathsf{bool}}$ for interval selection in the
two-digit form. It takes three rounds, and \BoolLT is its comparison step
(Protocol~\ref{prot:bool-lt}, \Cref{app:bool-compare}).
In the one-digit form, the parties open $h=H+\rho\bmod M$ for a value
$H\in\mathbb Z_M$ and read every bit
\[
1[H\ge\theta]=P[h]\oplus P[h-\theta\bmod M]\oplus 1[h\ge\theta]
\]
from the prefix sums $P$ of $e_\rho$, with no AND. An interval indicator is
then the sum $\sum_{u\in I_j}\delta_u$ of the \PointSelect indicators of the
interval $I_j$.

\begin{corollary}[Piecewise polynomials]
\label{cor:piecewise}
Let $g$ equal a public polynomial of degree at most $p$ on each of the $n+1$
intervals of public thresholds $\tau_1<\cdots<\tau_n$. The parties evaluate
$g$ on a shared value with one interval selection and $p$ multiplications.
\end{corollary}

The indicators select each coefficient by a local linear combination, and
Horner's rule evaluates the selected polynomial with $p$ multiplications.
\end{paperchanges}

\subsection{\changed{Truncation}}
\label{sec:comparison-truncation}

\begin{paperchanges}
We also obtain exact truncation from the carry of the low bits.

\begin{corollary}[Exact truncation]
\label{cor:exact-truncation}
Let $x'=x+r\bmod 2^k$, and let $u=1[x'\bmod 2^f<r\bmod 2^f]$ be the carry
from applying \Cref{lem:sign-of-signs} to the low $f$ bits. For every $x$,
\[
\floor{x/2^f}=\floor{x'/2^f}-\floor{r/2^f}-u
\quad\text{in }\Z{k-f}.
\]
For $x\in[0,2^{k-1})$ and $w=\msb(r)\,(1-\msb(x'))$,
\[
\floor{x/2^f}=\floor{x'/2^f}-\floor{r/2^f}-u+2^{k-f}w
\quad\text{in }\Z{k}.
\]
Each form opens one $k$-bit value and one value of \changed{$\ceil{f/b}+1$ bits.}
\changed{With bit entries in the \LTZ table, \BtwoA opens one additional bit.}
\end{corollary}
\end{paperchanges}

\changed{A signed value in $[-2^{k-2},2^{k-2})$ enters the second form after the
parties add the offset $2^{k-2}$ (Protocols~\ref{prot:tr}
and~\ref{prot:trunc}, \Cref{app:comparison-truncation-details}).}

TAU supports three methods for truncation within the same ring. Suppose a call
discards $s$ low bits. Exact truncation returns
$\floor{v/2^s}$ through Protocol~\ref{prot:trunc}. Probabilistic truncation
returns either $\floor{v/2^s}$ or $\ceil{v/2^s}$, with probabilities chosen so
that its expected value is $v/2^s$~\cite{catrina2010}. Local truncation applies
signed truncation independently to each additive share and requires no
communication~\cite{secureml2017}.

We write $\Trunc^\mu_{Q_t}$ for these methods, where
$\mu\in\{\mathsf{exact},\allowbreak\mathsf{prob},\allowbreak\mathsf{local}\}$. The protocol boxes
write simply $\Trunc_{Q_t}$; Appendix~\ref{app:selected-nonlinearity-params}
lists the \rededit{truncation widths}. When truncation also changes the output
ring from $\Z{k}$ to $\Z{k-s}$, we write $\TR_{k,s}$; this operation is exact.

\section{Key Transformer Protocols}
\label{sec:key-transformer-protocols}

This section presents TAU's secure protocols for the nonlinear
operations used in transformer inference.

\subsection{GeLU}
We define the GeLU activation function as
\[
\mathrm{GeLU}(x)=\frac{x}{2}\left(1+\mathrm{erf}\!\left(\frac{x}{\sqrt{2}}\right)\right).
\]

To approximate GeLU efficiently, Protocol~\ref{prot:gelu} first invokes \Trunc on every input to lower its precision \changed{and shrink the lookup tables}.
\changed{TAU's public shift $[m,m+1)\mapsto[m-\tfrac12,m+\tfrac12)$
centers each bin on its target $m$ before local or probabilistic rounding.} It then uses
\changed{$\IntervalSelect^{\mathsf{bool}}$ (\Cref{sec:bool-compare})} with public thresholds spanning $[-4,4]$. Following prior
work~\cite{sigma2024,shaft2025}, inputs in the left tail select the constant
$0$, while inputs in the right tail select the identity function. Inputs
within $[-4,4]$ select one of several short intervals, where an affine
function provides sufficient accuracy. We \changed{check all interval boundaries in parallel using a single $\IntervalSelect^{\mathsf{bool}}$ call (one AND per boundary)}, followed by a single secure multiplication to evaluate
the selected affine function with the coefficients in \Cref{tab:app-gelu-coeffs}.

\begin{table}[!htbp]
\begin{protocolspec}[breakable=false]
\label{prot:gelu}
\item[Protocol $\mathsf{GeLU}_{k,f,q}$.]
\item[Public data.] Comparison width $b_G$; ordered $Q_q$ integer thresholds
\changed{$\tau_1<\cdots<\tau_{t+1}$}, and affine pieces
$\{(a_{j,1},a_{j,0},c_j)\}_{j=0}^{t+1}$, where each $c_j$ is a $Q_q$
integer, $a_{j,1}$ is a $Q_f$ coefficient per integer step, and $a_{j,0}$ is
a $Q_f$ constant.
\item[Input.] One shared value $\sh{X}{k}$, where $X=\Fix_{k,f}(x)$.
\item[Output.] One shared $Q_f$ value $\sh{Y}{k}$ approximating
$\mathrm{GeLU}(x)$.
\item[Protocol.]
\begin{enumerate}[leftmargin=*]
  \item Invoke \Trunc to obtain precision $Q_q$\changed{, first subtracting
  $\rho=2^{f-q-1}$ when \Trunc is local or probabilistic ($\rho=0$ when it is
  exact)}:
  \[
  \sh{\widetilde U}{k}=\Trunc_{Q_q}(\sh{X}{k}\changed{{}-\rho}),
  \qquad
  \sh{U}{b_G}=\sh{\widetilde U}{b_G}.
  \]
  The second assignment locally reduces the shares modulo $2^{b_G}$.
  \item Invoke
  \[
  \begin{aligned}
  (\sh{\delta_j}{k})_{j=0}^{t+1}
  &\leftarrow \changed{\IntervalSelect^{\mathsf{bool}}_{b_G\to k,t+2}}\bigl(\sh{U}{b_G};\,
  \\[-2pt]
  &\hspace{7em}\changed{\tau_1,\dots,\tau_{t+1}}\bigr)
  \end{aligned}
  \]
  and select the corresponding affine coefficients:
  \[
  \begin{aligned}
  \sh{C}{k}&=\sum_{j=0}^{t+1} c_j \sh{\delta_j}{k},\\
  \sh{A_\ell}{k}&=\sum_{j=0}^{t+1} a_{j,\ell}\sh{\delta_j}{k},
  &&\ell\in\{0,1\}.
  \end{aligned}
  \]
  \item Evaluate the affine piece with one secure multiplication:
  \[
  \sh{Y}{k}=\sh{A_1}{k}
  (\sh{\widetilde U}{k}-\sh{C}{k})+\sh{A_0}{k}.
  \]
\end{enumerate}
\item[Cost.] One input truncation, one \changed{\BoolLT call with its
\BtwoA lifts}, and one secure
multiplication round.
\end{protocolspec}
\end{table}

\subsection{RadixSoftmax}
For a row $\mathbf{x}=(x_0,\dots,x_{m-1})$, exact softmax is
\[
\mathrm{softmax}(\mathbf{x})_i = \frac{e^{x_i}}{\sum_{j=0}^{m-1}e^{x_j}}.
\]
Implementations usually evaluate it in the equivalent stabilized form
\[
\mathrm{softmax}(\mathbf{x})_i
=
\frac{e^{x_i-\max_j x_j}}{\sum_{\ell} e^{x_\ell-\max_j x_j}},
\]

which keeps every exponent input nonpositive.  Computing the exact maximum in
MPC requires a comparison tree: Sigma and prior work use
$2\lceil\log_2 m\rceil$ rounds for a row of length $m$~\cite{sigma2024},
whereas \changed{Zheng et al.~\cite{zheng2023softmax} and SHAFT~\cite{shaft2025}
propose constant-round alternatives}.
\changed{Zheng et al.'s approximation can fail to converge when the logit
spread exceeds the number of iterations. At row length $128$, SHAFT reports
$256$ rounds for Zheng et al.\ and $41$ for its own protocol, which clips
logits to $[-4,12]$~\cite[Sec.~IV-B and Table~V]{shaft2025}.
\changed{Our approach---\RadixSoftmax{}---}takes \updatedresult{softmax-128-tau-rounds} rounds at the same length
and has lower mean row-$L_1$ error than SHAFT in every GPT-2 logit-spread bin
we tested (\Cref{tab:eval-nonlinear-units,tab:eval-radix-robustness}).}

\begin{wideprotocolfloat}[breakable=false]
\label{prot:radixsoftmax}
\item[Protocol $\mathsf{RadixSoftmax}_{k,f}$.]
\item[Public data.] \changed{The candidate shifts, the exponential lookup
table $T$, and the parameters for approximating $1/u$ on $[1/2,1]$.
\changed{In \Cref{tab:app-softmax-params}, we detail their values and bit widths.}}
\item[Input.] A shared row $(\sh{X_0}{k},\ldots,\sh{X_{m-1}}{k})$, where
$X_i=\Fix_{k,f}(x_i)$.
\item[Output.] A shared $Q_f$ row $(\sh{P_0}{k},\ldots,\sh{P_{m-1}}{k})$
approximating $\operatorname{softmax}(\mathbf{x})$.
\item[Protocol.]\leavevmode
\setlength{\abovedisplayskip}{2.5pt}
\setlength{\belowdisplayskip}{2.5pt}
\setlength{\abovedisplayshortskip}{2pt}
\setlength{\belowdisplayshortskip}{2pt}
\begin{enumerate}[leftmargin=1.2em,itemsep=3pt,topsep=2pt,parsep=0pt]
  \item \emph{Find the shift.} \changed{Locally set
  $\sh{X'_i}{b}=\sh{X_i}{b}+O$. Open $d_i=X'_i+r_i\bmod 2^b$ and, as in
  \Cref{cor:few-digits}, obtain with one AND the carry
  $c_i=1[d_i\bmod 2^{f+2}<r_i\bmod 2^{f+2}]$, lifted to $\mathbb Z_M$. Then
  \[
  \sh{H_i}{b-f-2}=\floor{d_i/2^{f+2}}-\sh{\floor{r_i/2^{f+2}}}{b-f-2}-\sh{c_i}{b-f-2},
  \]
  so that $H_i=\floor{X'_i/2^{f+2}}$. Open $h_i=H_i+\rho_i\bmod M$ and read locally, from the prefix sums of
  $e_{\rho_i}$, the bits $\sh{t_{i,c}}{1}=\sh{1[H_i\ge \theta_0+c]}{1}$ for
  $0\le c\le 64$ (\Cref{cor:few-digits}). Lift $t_{i,c}$ for
  $1\le c\le 63$ to $\Z{b_c}$, count
  $\sh{n_c}{b_c}=\sum_{i=0}^{m-1}\sh{t_{i,c}}{b_c}$, and obtain
  $o_c=1[n_c\ne0]$ from one masked opening of $n_c$ and the point vector of
  its mask. Lift $o_c$ to $\Z{b_z}$ and set
  \[
  \sh{S}{b_z}=2^{f+2}\Bigl(\theta_0+1+\sum_{c=1}^{63}\sh{o_c}{b_z}\Bigr),
  \qquad
  u_i=t_{i,0}\oplus t_{i,64},
  \qquad
  v_i=t_{i,64}.
  \]}

  \item \emph{Exponent.} In the stated working rings,
  invoke \Trunc to lower the precision of the shifted input, then locally
  reduce the result modulo $2^{b_e}$ \changed{to get the unsigned index $A_i$}:
  \[
  \sh{Z_i}{b_z}=\sh{S-\changed{X'_i}}{b_z},
  \qquad
  \sh{\widetilde A_i}{b_z}=\Trunc_{Q_{q_e}}(\sh{Z_i}{b_z}),
  \qquad
  \sh{A_i}{b_e}=\sh{\widetilde A_i}{b_e}.
  \]
  \changed{Open $a_i=A_i+s_i\bmod 2^{b_e}$. From the point vectors of the
  $8$-bit low digit and the high digit of $s_i$, read locally the table bits
  $\sh{E_{i,\beta}}{1}=\sh{T[A_i\bmod 2^8]_\beta}{1}$ for $0\le\beta\le F_e$,
  and compute in one AND round the gate
  $\sh{g_i}{1}=\sh{u_i}{1}\wedge\sh{1[A_i<2^8]}{1}$, as in \Cref{cor:few-digits}. The parties multiply the shared $g_i$ into every table bit in parallel and use $v_i$ to set the top bit:
  \[
  \sh{\widehat E_i}{k}=\sum_{\beta=0}^{F_e}2^\beta\,\BtwoA_k\bigl(
  \sh{g_i}{1}\wedge\sh{E_{i,\beta}}{1}\oplus 1[\beta=F_e]\sh{v_i}{1}\bigr).
  \]}

  \item \emph{Reciprocal.} Let
  $\sh{D}{k}=\sum_i\sh{\widehat E_i}{k}$ and locally reduce it to
  $\sh{D}{b_D}$. Invoke
  \[
  (\sh{\lambda_j}{k})_{j=0}^{J-1}
  \leftarrow
  \IntervalSelect_{b_D\to k,J}
  (\sh{D}{b_D};U_1+1,\ldots,U_{J-1}+1),
  \qquad
  \sh{\alpha}{k}=\sum_{j=0}^{J-1}\alpha_j\sh{\lambda_j}{k}.
  \]
  The selected factor places
  \[
  \sh{\eta}{k}=\Trunc_{Q_{F_e}}
  (\sh{\alpha}{k}\sh{D}{k})
  \]
  in $[1/2,1]$. Compute
  \[
  \sh{\widehat R}{k}=\nu_0+
  \Trunc_{Q_{F_r}}(\nu_1\sh{\eta}{k})
  \approx\frac{1}{\eta}.
  \]

  \item \emph{Return the result.} For each coordinate, output
  \[
  \sh{P_i}{k}=\Trunc_{Q_f}
  (\sh{\widehat E_i}{k}\sh{\alpha}{k}\sh{\widehat R}{k}).
  \]
\end{enumerate}

\noindent\textit{Cost.} All coordinates run in parallel. \changed{Per
coordinate, shift selection opens a $b$-bit and a $(b-f-2)$-bit masked value,
uses one AND, and lifts $64$ bits. Per row, it opens $63$ masked counts. It
takes seven online rounds, or eight when $b_c>8$. Exponent evaluation uses one
\Trunc, one $b_e$-bit opening, two AND rounds, and a lift of $F_e+1$ bits, in
five rounds.} Once per row,
the reciprocal uses one \IntervalSelect, one truncated normalization
multiplication, and one \Trunc. Each output adds one truncated three-input
multiplication.
\end{wideprotocolfloat}

\changed{\RadixSoftmax's core technique is avoiding a full comparison tree by
choosing} a coarse shift from a constant-sized public list. \changed{The
candidates are multiples of a public step size $s$ (we set $s=4$)
in $(w_0,w_0+256]$. If the largest logit lies in $[w_0,w_0+256)$,
the shift is the first candidate strictly above it. We find it by counting
how many logits reach each candidate (\Cref{lem:shift-counting}). Logits below $w_0$ get weight
$0$, and logits from $w_0+256$ up get exponent $1$.} As shown in
\Cref{sec:eval-radix-robustness}, \changed{the protocol} remains accurate across the
logit spreads observed in practice.

\begin{paperchanges}
\begin{lemma}[Shift by counting]
\label[lemma]{lem:shift-counting}
For public candidates $\theta_1<\cdots<\theta_C$ and a row $\mathbf{x}$, let
$n_c=\#\{i:x_i\ge\theta_c\}$. Then
\[
\#\{c:n_c\ne 0\}=\#\{c:\theta_c\le\max_i x_i\},
\]
so the number of nonzero counts identifies the smallest candidate above the row
maximum\changed{, if one exists}.
\end{lemma}

The protocol needs one interval selection per logit, and one sum and one zero
test per candidate, in constant rounds.
\end{paperchanges}

After shifting the inputs, Protocol~\ref{prot:radixsoftmax} invokes \Trunc on each input
\changed{and reads the exponent from one $256$-entry public table through
Boolean point vectors, gated to zero outside the table and below the window.}
Finally, to compute the inverse,
\IntervalSelect chooses a power-of-two factor that places the denominator in
$[1/2,1]$, where one affine function \changed{approximates the reciprocal} without iterative division.

\subsection{LayerNorm/RMSNorm}
For $\mathbf{x}=(x_1,\dots,x_H)$, exact LayerNorm is
\[
\mu = \frac{1}{H}\sum_i x_i,
\qquad
\sigma^2 = \frac{1}{H}\sum_i (x_i-\mu)^2,
\]
\[
\LayerNormP(\mathbf{x})_i
=
\gamma_i\frac{x_i-\mu}{\sqrt{\sigma^2+\varepsilon}}+\beta_i.
\]
The parties share the learned parameters $\gamma$ and $\beta$ with the other
model weights. RMSNorm omits the mean and may also omit $\beta$. Following
Sigma~\cite{sigma2024}, we write both protocols using
\[
z_i = x_i - \mu,\qquad
w = \sum_i z_i^2 + \varepsilon H.
\]
Then
\[
\frac{1}{\sqrt{\sigma^2+\varepsilon}}
=
\frac{\sqrt{H}}{\sqrt{w}}.
\]
Thus both protocols need the reciprocal square root of one positive scalar. At a high-level, the protocol first invokes \IntervalSelect to
choose a power-of-two factor, multiplies by that factor and invokes \Trunc to
place $w$ in the normalized range $[1,2)$. It then invokes \IntervalSelect again to choose a public
reciprocal-square-root value. Protocol~\ref{prot:norm} shows the full
protocol, and Appendix~\ref{app:selected-nonlinearity-params} lists the
selected parameters.

When a linear layer with weights $W$ and bias $b$ immediately follows
normalization, we can rewrite the two operations as one linear map. Let
$\hat z_i=z_iR$ denote the normalized value. Then
\[
(\gamma\odot \hat z+\beta)W+b
=
\hat z\,\operatorname{diag}(\gamma)W+\beta W+b.
\]
Setting
\[
W'=\operatorname{diag}(\gamma)W,
\qquad
b'=\beta W+b
\]
gives the equivalent output $\hat zW'+b'$. The protocol therefore does not
need a separate secure multiplication by $\gamma$ after normalization.

\begin{twocolumnprotocol}
\label{prot:norm}
\item[Protocol $\mathsf{Norm}_{k,f}$.]
\item[Public data.] Hidden size $H$, reduced precision $q$, public constants
$\widehat{H^{-1}}$ and $\widehat{\varepsilon H}$ at their stated precisions,
comparison widths $b_W,b_N$,
power-of-two bounds and scales $(\tau^{(2)}_e,\alpha_e)$, inner thresholds $\nu_1<\cdots<\nu_s$,
and table $T_H[e,r]$.  Appendix~\ref{app:selected-nonlinearity-params} lists
all parameters.
\item[Input.] One shared $Q_f$ vector
$\sh{\mathbf{X}}{k}=(\sh{X_1}{k},\dots,\sh{X_H}{k})$ and, when this protocol
applies LayerNorm's learned scale and bias, shared $Q_f$ parameters
$\sh{\Gamma_i}{k},\sh{B_i}{k}$.
The resulting $W_q$ must be positive and lie in the public outer
range $[\tau^{(2)}_0,\tau^{(2)}_E)$.
\item[Output.] One shared $Q_f$ vector approximating LayerNorm or RMSNorm.
\item[Protocol.]\leavevmode
\setlength{\abovedisplayskip}{5pt}
\setlength{\belowdisplayskip}{5pt}
\setlength{\abovedisplayshortskip}{3pt}
\setlength{\belowdisplayshortskip}{3pt}
\begin{enumerate}[leftmargin=1.2em,nosep]
  \item Set $\sh{M}{k}=0$ for RMSNorm.  For LayerNorm, compute
  \[
  \sh{M}{k}=\Trunc_{Q_f}\!\left(
  \left(\sum_{i=1}^{H}\sh{X_i}{k}\right)\widehat{H^{-1}}
  \right).
  \]
  \item Form the centered values and squared-norm term
  \[
  \sh{Z_i}{k}=\sh{X_i}{k}-\sh{M}{k},
  \qquad
  \sh{W}{k}=\sum_{i=1}^{H}\sh{Z_i}{k}^2+
  \widehat{\varepsilon H}
  \]
  \item Invoke \Trunc on $W$, then invoke \IntervalSelect and choose the
  corresponding public factor:
  \[
  \begin{gathered}
  \sh{W_q}{k}=\Trunc_{Q_q}(\sh{W}{k}),\\
  \sh{W_q^{\mathrm{cmp}}}{b_W}=\sh{W_q}{b_W}.
  \end{gathered}
  \]
  \[
  \begin{gathered}
  (\sh{\lambda_0}{k},\dots,\sh{\lambda_{E-1}}{k})
  \leftarrow\\
  \IntervalSelect_{b_W\to k,E}\bigl(
  \sh{W_q^{\mathrm{cmp}}}{b_W};
  \tau^{(2)}_1,\dots,\tau^{(2)}_{E-1}\bigr).
  \end{gathered}
  \]
  \[
  \sh{A}{k}=\sum_{e=0}^{E-1}\alpha_e\sh{\lambda_e}{k}.
  \]

  \columnbreak
  \item Multiply by the selected factor, invoke \Trunc, and use
  \IntervalSelect to locate the resulting value in $[1,2)$:
  \[
  \begin{gathered}
  \sh{\widetilde W}{k}=\Trunc_{Q_q}
  \!\left(\sh{A}{k}\sh{W_q}{k}\right),\\
  \sh{\widetilde W^{\mathrm{cmp}}}{b_N}=\sh{\widetilde W}{b_N}.
  \end{gathered}
  \]
  \[
  \begin{gathered}
  (\sh{\omega_0}{k},\dots,\sh{\omega_s}{k})
  \leftarrow\\
  \IntervalSelect_{b_N\to k,s+1}\bigl(
  \sh{\widetilde W^{\mathrm{cmp}}}{b_N};
  \nu_1,\dots,\nu_s\bigr).
  \end{gathered}
  \]
  Each party locally reduces $W_q$ and $\widetilde W$ to the comparison ring
  used by its \IntervalSelect call. On the expected input domain,
  $\widetilde W$ represents a value in $[1,2)$.

  \item Select the reciprocal-square-root table entry:
  \[
  \sh{R}{k}=
  \sum_{e=0}^{E-1}\sum_{r=0}^{s}
  T_H[e,r]\sh{\lambda_e}{k}\sh{\omega_r}{k}
  \approx
  \frac{\sqrt{H}}{\sqrt{w}}.
  \]

 \item If this protocol applies the learned scale and bias, output
\[
\sh{Y_i}{k}
=
\Trunc_{Q_f}\!\left(
\sh{Z_i}{k}\sh{R}{k}\sh{\Gamma_i}{k}
\right)
+
\sh{B_i}{k}.
\]
If the parameters of the following linear map already include the learned
scale and bias, output only the normalized value:
\[
\sh{\widehat Z_i}{k}
=
\Trunc_{Q_f}\!\left(
\sh{Z_i}{k}\sh{R}{k}
\right).
\]

\end{enumerate}

\noindent\textit{Cost.} LayerNorm adds one \Trunc for the mean; RMSNorm does not. The $H$ squares take one parallel round. Each vector then uses two \Trunc, two \IntervalSelect, one multiplication, and one round of $E(s+1)$ table products. All outputs run in parallel. Each uses a three-input multiplication, \Trunc, and bias addition, or one multiplication and \Trunc if the next linear map absorbs the scale and bias.
\end{twocolumnprotocol}

\Needspace{5\baselineskip}
\section{Evaluation}
\label{sec:evaluation}
For a fair comparison, we follow SHAFT's methodology when
comparing TAU with SHAFT and Sigma~\cite{shaft2025,sigma2024}.  We first
compare standalone nonlinear protocols and then full private
inference using GPT-2 and BERT.  We also evaluate task accuracy and test \RadixSoftmax across a
broad range of logits because its constant-round construction is new.

\subsection{Experimental Setup}
\label{sec:eval-setup}

\textbf{Platform and workloads.}
We run all performance benchmarks on one AWS \texttt{g6e.8xlarge} instance with
an NVIDIA L40S GPU (48~GB). We evaluate GPT-2 next-token inference at sequence lengths $64$ and $128$, and
complete BERT-base and BERT-large QNLI classification at length $128$, using
the same checkpoint for each workload\footnote{The checkpoints are
\nolinkurl{openai-community/gpt2},
\nolinkurl{andeskyl/bert-base-cased-qnli}, and
\nolinkurl{andeskyl/bert-large-cased-qnli}}.

\changed{We use GPT-2 and BERT to benchmark TAU against state-of-the-art systems
such as SHAFT and Sigma. We also run TAU on a newer model, Gemma~4 E4B
(\nolinkurl{google/gemma-4-E4B-it}), at sequence length $64$.}

\textbf{Arithmetic configuration.} TAU uses a $52$-bit ring with $12$
fractional bits for standalone nonlinear invocations and a $56$-bit ring with
$12$ fractional bits for complete-model inference.

\textbf{Methodology.}
We follow SHAFT's timing method~\cite{shaft2025}.  TAU and SHAFT
entries are arithmetic means of five measured runs; one full warmup and all
setup occur before timing.  For nonlinear invocations, we report aggregate
time, maximum per-party communication, and rounds.
\changed{Time and traffic include the parties' preprocessing.}

For complete inference, SHAFT defines the reported time as
\begin{equation}
\label{eq:eval-time}
  T(B,L)=T_{\mathrm{comp}}+\frac{2C}{B}+RL.
\end{equation}
Here, $T_{\mathrm{comp}}$ denotes measured computation time \changed{for one party}, $C$ is the maximum
communication sent by either party, $B$ is bandwidth, and $R$ and $L$ are
rounds and latency.  The factor $2$ accounts for the two parties.  We use
$1$~\changed{GiB/s}/$0.5$~ms LAN and $400$~\changed{MiB/s}/$4$~ms WAN profiles.

For Sigma, we use SHAFT's calculation~\cite{shaft2025}: Sigma's
computation and key-generation times plus the time needed to send its online
messages and keys.
\begin{equation}
\label{eq:eval-sigma-time}
  T_{\mathrm{Sigma}}(B)=T_{\mathrm{comp}}+T_{\mathrm{keygen}}
  +\frac{2(C_{\mathrm{online}}+K)}{B}.
\end{equation}
Here, $C_{\mathrm{online}}$ is Sigma's per-party online
communication and $K$ is its per-party key size.  Like SHAFT, we report Sigma
only for LAN because Sigma does not report rounds.

\subsection{Nonlinear Protocols}
\label{sec:eval-nonlinear}

The nonlinear layers are where the systems differ, so we first
compare TAU and SHAFT Softmax and GeLU invocations at transformer
dimensions.
\Cref{tab:eval-nonlinear-units} reports time, communication, and
rounds for these directly comparable invocations.
We also report TAU's standalone LayerNorm protocol at a
representative transformer shape; SHAFT does not introduce or benchmark a
standalone LayerNorm protocol, so its entry is N/A.

\begin{table*}[!tp]
\centering
\normalsize
\caption{Standalone Softmax, GeLU, and LayerNorm performance. Bold marks the
best value in each comparison. \changed{Shapes are (rows, row length).}}
\label{tab:eval-nonlinear-units}
\setlength{\tabcolsep}{5pt}
\renewcommand{\arraystretch}{1.08}
\begin{tabular}{@{}llrrrcc@{}}
\toprule
Function & Framework & Time (s) & Comm. (MiB) & Rounds
& \multicolumn{2}{c}{TAU vs. SHAFT} \\
\cmidrule(lr){6-7}
& & & & & Speedup & Comm. reduction \\
\midrule
\multirow{2}{*}{Softmax $(1,128)$}
 & TAU
 & \textbf{\updatedresult{softmax-128-tau-time}}
 & \textbf{\updatedresult{softmax-128-tau-comm}}
 & \textbf{\updatedresult{softmax-128-tau-rounds}}
 & \multirow{2}{*}{{\bfseries\boldmath\updatedresult{softmax-128-time-speedup-vs-shaft}}}
 & \multirow{2}{*}{{\bfseries\boldmath\updatedresult{softmax-128-comm-reduction-vs-shaft}}} \\
 & SHAFT
 & \resultvalue{softmax-128-shaft-time}
 & \updatedresult{softmax-128-shaft-comm}
 & \resultvalue{softmax-128-shaft-rounds} & & \\
\midrule
\multirow{2}{*}{GeLU $(128,3072)$}
 & TAU
 & \textbf{\updatedresult{gelu-3072-tau-time}}
 & \textbf{\updatedresult{gelu-3072-tau-comm}}
 & \textbf{\resultvalue{gelu-3072-tau-rounds}}
 & \multirow{2}{*}{{\bfseries\boldmath\updatedresult{gelu-3072-time-speedup-vs-shaft}}}
 & \multirow{2}{*}{{\bfseries\boldmath\updatedresult{gelu-3072-comm-reduction-vs-shaft}}} \\
 & SHAFT
 & \resultvalue{gelu-3072-shaft-time}
 & \updatedresult{gelu-3072-shaft-comm}
 & \resultvalue{gelu-3072-shaft-rounds} & & \\
\midrule
\multirow{2}{*}{GeLU $(128,4096)$}
 & TAU
 & \textbf{\updatedresult{gelu-4096-tau-time}}
 & \textbf{\updatedresult{gelu-4096-tau-comm}}
 & \textbf{\resultvalue{gelu-4096-tau-rounds}}
 & \multirow{2}{*}{{\bfseries\boldmath\updatedresult{gelu-4096-time-speedup-vs-shaft}}}
 & \multirow{2}{*}{{\bfseries\boldmath\updatedresult{gelu-4096-comm-reduction-vs-shaft}}} \\
 & SHAFT
 & \resultvalue{gelu-4096-shaft-time}
 & \updatedresult{gelu-4096-shaft-comm}
 & \resultvalue{gelu-4096-shaft-rounds} & & \\
\midrule
\multirow{2}{*}{LayerNorm $(128,768)$}
 & TAU
 & \updatedresult{ln-768-tau-time}
 & \resultvalue{ln-768-tau-comm}
 & \resultvalue{ln-768-tau-rounds}
 & \multirow{2}{*}{N/A}
 & \multirow{2}{*}{N/A} \\
 & SHAFT
 & \multicolumn{3}{c}{N/A} & & \\
\bottomrule
\end{tabular}
\end{table*}

At the evaluated parameters, TAU's complete Softmax protocol is
\updatedresult{softmax-latency-vs-shaft} than SHAFT while reducing maximum
per-party communication by \updatedresult{softmax-communication-reduction}.
Its complete GeLU protocol is \updatedresult{gelu-latency-vs-shaft} than SHAFT while
reducing communication by \updatedresult{nonlinear-communication-reduction}.
\changed{TAU more than halves the total round count for both nonlinearities SHAFT targets.
Counting preprocessing and online execution, GeLU takes \resultvalue{gelu-3072-tau-rounds} rounds
versus SHAFT's \resultvalue{gelu-3072-shaft-rounds}, and \RadixSoftmax takes
\resultvalue{softmax-128-tau-rounds} versus \resultvalue{softmax-128-shaft-rounds} at row length $128$.}

\subsection{Private Transformer Inference}
\label{sec:eval-e2e}

We next ask whether the protocol-level gains carry through to complete models.
\Cref{tab:eval-e2e-main} compares TAU and SHAFT on GPT-2 generation
and BERT classification.  Following SHAFT, we also include
measurements from our run of Sigma's unmodified artifact, which omits the
embedding and output layers.  We compute its LAN time with
\Cref{eq:eval-sigma-time}.  Sigma does not report the rounds needed to
calculate WAN time.

\begin{table*}[!tp]
\centering
\normalsize
\caption{TAU, SHAFT, and Sigma on GPT-2 and BERT inference. Bold marks the
best value in each comparison. \changed{Fixed-weight entries for GPT-2 and BERT are per-query communication estimates (\Cref{app:cost-breakdown}). Gemma uses fixed weights.}}
\label{tab:eval-e2e-main}
\setlength{\tabcolsep}{3.5pt}
\renewcommand{\arraystretch}{1.08}
\begin{tabular}{@{}llrrrccc@{}}
\toprule
Model & Framework & \multicolumn{2}{c}{Time (s)} & Comm. (GiB)
& \multicolumn{3}{c}{TAU vs. SHAFT / Sigma} \\
\cmidrule(lr){3-4}\cmidrule(lr){6-8}
& & LAN & WAN & & LAN speedup & WAN speedup & Comm. reduction \\
\midrule
\multirow{3}{*}{GPT-2 ($m=64$)}
 & TAU
 & \textbf{\updatedresult{gpt64-tau-lan}}
 & \textbf{\updatedresult{gpt64-tau-wan}}
 & \textbf{\updatedresult{gpt64-tau-comm}}
 & \multirow{3}{*}{{\bfseries\boldmath\updatedresult{gpt64-lan-speedup-vs-shaft} / \updatedresult{gpt64-lan-speedup-vs-sigma}}}
 & \multirow{3}{*}{{\bfseries\boldmath\updatedresult{gpt64-wan-speedup-vs-shaft}} / N/A}
 & \multirow{3}{*}{{\bfseries\boldmath\updatedresult{gpt64-comm-reduction-vs-shaft} / \updatedresult{gpt64-comm-reduction-vs-sigma}}} \\
 & SHAFT
 & \updatedresult{gpt64-shaft-lan}
 & \updatedresult{gpt64-shaft-wan}
 & \updatedresult{gpt64-shaft-comm} & & & \\
 & Sigma
 & \updatedresult{gpt64-sigma-lan-lower-bound}
 & N/A
 & \updatedresult{gpt64-sigma-comm} & & & \\
 \multicolumn{2}{@{}l}{\changed{TAU, fixed model weights (computed)}}
 & \changed{--} & \changed{--}
 & \updatedresult{gpt64-tau-fixedw-comm} & & &
 \updatedresult{gpt64-fixedw-comm-reduction-vs-shaft} \\
 \multicolumn{2}{@{}l}{\changed{SHAFT, fixed model weights (computed)}}
 & \changed{--} & \changed{--}
 & \updatedresult{gpt64-shaft-fixedw-comm} & & & \\
\midrule
\multirow{3}{*}{GPT-2 ($m=128$)}
 & TAU
 & \textbf{\updatedresult{gpt128-tau-lan}}
 & \textbf{\updatedresult{gpt128-tau-wan}}
 & \textbf{\updatedresult{gpt128-tau-comm}}
 & \multirow{3}{*}{{\bfseries\boldmath\updatedresult{gpt128-lan-speedup-vs-shaft} / \updatedresult{gpt128-lan-speedup-vs-sigma}}}
 & \multirow{3}{*}{{\bfseries\boldmath\updatedresult{gpt128-wan-speedup-vs-shaft}} / N/A}
 & \multirow{3}{*}{{\bfseries\boldmath\updatedresult{gpt128-comm-reduction-vs-shaft} / \updatedresult{gpt128-comm-reduction-vs-sigma}}} \\
 & SHAFT
 & \updatedresult{gpt128-shaft-lan}
 & \updatedresult{gpt128-shaft-wan}
 & \updatedresult{gpt128-shaft-comm} & & & \\
 & Sigma
 & \updatedresult{gpt128-sigma-lan-lower-bound}
 & N/A
 & \updatedresult{gpt128-sigma-comm} & & & \\
 \multicolumn{2}{@{}l}{\changed{TAU, fixed model weights (computed)}}
 & \changed{--} & \changed{--}
 & \updatedresult{gpt128-tau-fixedw-comm} & & &
 \updatedresult{gpt128-fixedw-comm-reduction-vs-shaft} \\
 \multicolumn{2}{@{}l}{\changed{SHAFT, fixed model weights (computed)}}
 & \changed{--} & \changed{--}
 & \updatedresult{gpt128-shaft-fixedw-comm} & & & \\
\midrule
\multirow{3}{*}{BERT-base QNLI}
 & TAU
 & \textbf{\updatedresult{bertbase-tau-lan}}
 & \textbf{\updatedresult{bertbase-tau-wan}}
 & \textbf{\updatedresult{bertbase-tau-comm}}
 & \multirow{3}{*}{{\bfseries\boldmath\updatedresult{bertbase-lan-speedup-vs-shaft} / \updatedresult{bertbase-lan-speedup-vs-sigma}}}
 & \multirow{3}{*}{{\bfseries\boldmath\updatedresult{bertbase-wan-speedup-vs-shaft}} / N/A}
 & \multirow{3}{*}{{\bfseries\boldmath\updatedresult{bertbase-comm-reduction-vs-shaft} / \updatedresult{bertbase-comm-reduction-vs-sigma}}} \\
 & SHAFT
 & \updatedresult{bertbase-shaft-lan}
 & \updatedresult{bertbase-shaft-wan}
 & \updatedresult{bertbase-shaft-comm} & & & \\
 & Sigma
 & \updatedresult{bertbase-sigma-lan-lower-bound}
 & N/A
 & \updatedresult{bertbase-sigma-comm} & & & \\
 \multicolumn{2}{@{}l}{\changed{TAU, fixed model weights (computed)}}
 & \changed{--} & \changed{--}
 & \updatedresult{bertbase-tau-fixedw-comm} & & &
 \updatedresult{bertbase-fixedw-comm-reduction-vs-shaft} \\
 \multicolumn{2}{@{}l}{\changed{SHAFT, fixed model weights (computed)}}
 & \changed{--} & \changed{--}
 & \updatedresult{bertbase-shaft-fixedw-comm} & & & \\
\midrule
\multirow{3}{*}{BERT-large QNLI}
 & TAU
 & \textbf{\updatedresult{bertlarge-tau-lan}}
 & \textbf{\updatedresult{bertlarge-tau-wan}}
 & \textbf{\updatedresult{bertlarge-tau-comm}}
 & \multirow{3}{*}{{\bfseries\boldmath\updatedresult{bertlarge-lan-speedup-vs-shaft} / \updatedresult{bertlarge-lan-speedup-vs-sigma}}}
 & \multirow{3}{*}{{\bfseries\boldmath\updatedresult{bertlarge-wan-speedup-vs-shaft}} / N/A}
 & \multirow{3}{*}{{\bfseries\boldmath\updatedresult{bertlarge-comm-reduction-vs-shaft} / \updatedresult{bertlarge-comm-reduction-vs-sigma}}} \\
 & SHAFT
 & \updatedresult{bertlarge-shaft-lan}
 & \updatedresult{bertlarge-shaft-wan}
 & \updatedresult{bertlarge-shaft-comm} & & & \\
 & Sigma
 & \updatedresult{bertlarge-sigma-lan-lower-bound}
 & N/A
 & \updatedresult{bertlarge-sigma-comm} & & & \\
 \multicolumn{2}{@{}l}{\changed{TAU, fixed model weights (computed)}}
 & \changed{--} & \changed{--}
 & \updatedresult{bertlarge-tau-fixedw-comm} & & &
 \updatedresult{bertlarge-fixedw-comm-reduction-vs-shaft} \\
 \multicolumn{2}{@{}l}{\changed{SHAFT, fixed model weights (computed)}}
 & \changed{--} & \changed{--}
 & \updatedresult{bertlarge-shaft-fixedw-comm} & & & \\
\midrule
\changed{Gemma~4 E4B ($m=64$)}
 & \changed{TAU}
 & \changed{31.59}
 & \changed{59.77}
 & \changed{3.01} & \changed{--} & \changed{--} & \changed{--} \\
\bottomrule
\end{tabular}
\end{table*}

Across the four \changed{GPT-2 and BERT} workloads, TAU is
\updatedresult{e2e-shaft-lan} faster than SHAFT on LAN and
\updatedresult{e2e-shaft-wan} faster on WAN, with
\updatedresult{e2e-shaft-communication} less communication.

Similarly, across the same benchmarks, TAU is
\updatedresult{e2e-sigma-lan-speedup} faster than Sigma and uses
\updatedresult{e2e-sigma-communication-reduction} less communication, despite also
executing the embedding and output layers that Sigma omits.

\changed{With fixed model weights, TAU uses \updatedresult{e2e-fixedw-shaft-communication}
less communication per query than SHAFT (\Cref{app:cost-breakdown}).}
\changed{With fixed weights, a Gemma~4 E4B query at length $64$ takes $31.59$~s on LAN
and sends at most $3.01$~GiB per party.}

\changed{\Cref{tab:cost-breakdown} separates preprocessing from online computation
and communication. TAU's total computation time is shorter than Sigma's key
generation alone on all four GPT-2 and BERT workloads.}

\begin{table*}[!tp]
\centering
\color{paperchange}
\caption{\changed{TAU's computation, communication and stored preprocessing per query and party, with Sigma's key-generation time for comparison.}}
\label{tab:cost-breakdown}
\begin{tabular}{@{}lrrrrrrr@{}}
\toprule
& \multicolumn{3}{c}{$T_{\mathrm{comp}}$ (s)} & \multicolumn{2}{c}{Comm.\ (GiB)} & Storage & Sigma keygen \\
\cmidrule(lr){2-4}\cmidrule(lr){5-6}
Workload & total & prep. & online & online & prep. & (GiB) & (s) \\
\midrule
GPT-2 ($m=64$) & \updatedresult{gpt64-breakdown-tcomp} & \updatedresult{gpt64-breakdown-prep-time} & \updatedresult{gpt64-breakdown-online-time} & \updatedresult{gpt64-breakdown-online-comm} & \updatedresult{gpt64-breakdown-prep-comm} & \updatedresult{gpt64-breakdown-storage} & \updatedresult{gpt64-sigma-keygen-time} \\
GPT-2 ($m=128$) & \updatedresult{gpt128-breakdown-tcomp} & \updatedresult{gpt128-breakdown-prep-time} & \updatedresult{gpt128-breakdown-online-time} & \updatedresult{gpt128-breakdown-online-comm} & \updatedresult{gpt128-breakdown-prep-comm} & \updatedresult{gpt128-breakdown-storage} & \updatedresult{gpt128-sigma-keygen-time} \\
BERT-base & \updatedresult{bertbase-breakdown-tcomp} & \updatedresult{bertbase-breakdown-prep-time} & \updatedresult{bertbase-breakdown-online-time} & \updatedresult{bertbase-breakdown-online-comm} & \updatedresult{bertbase-breakdown-prep-comm} & \updatedresult{bertbase-breakdown-storage} & \updatedresult{bertbase-sigma-keygen-time} \\
BERT-large & \updatedresult{bertlarge-breakdown-tcomp} & \updatedresult{bertlarge-breakdown-prep-time} & \updatedresult{bertlarge-breakdown-online-time} & \updatedresult{bertlarge-breakdown-online-comm} & \updatedresult{bertlarge-breakdown-prep-comm} & \updatedresult{bertlarge-breakdown-storage} & \updatedresult{bertlarge-sigma-keygen-time} \\
\bottomrule
\end{tabular}
\end{table*}

\changed{\textbf{Preprocessing without a provider.}
\changed{For evaluation, TAU and SHAFT use CrypTen~\cite{crypten} and exclude the cost of generating
generic correlations. Sigma relies on a dealer for its FSS keys and excludes the
cost of two-party key generation~\cite[Table~9]{sigma2024}.}
\Cref{tab:eval-provider-free} estimates the nonlinear preprocessing each
system would generate in two-party computation. In AND-triple equivalents,
SHAFT requires \updatedresult{2pc-and-shaft-over-tau} as many as TAU. Generating
Sigma's keys in a generic two-party circuit requires over
\updatedresult{2pc-and-sigma-over-tau} as many.}

\begin{table}[!htbp]
\centering
\color{paperchange}
\normalsize
\caption{\changed{Estimated nonlinear preprocessing per query in AND-triple equivalents (\Cref{app:cost-breakdown}).}}
\label{tab:eval-provider-free}
\setlength{\tabcolsep}{6pt}
\begin{tabular}{@{}lrrr@{}}
\toprule
Model & TAU & SHAFT & Sigma \\
\midrule
GPT-2 ($m=64$)
  & {\bfseries\boldmath\updatedresult{gpt64-2pc-and-tau}}
  & \updatedresult{gpt64-2pc-and-shaft}
  & \updatedresult{gpt64-2pc-and-sigma} \\
GPT-2 ($m=128$)
  & {\bfseries\boldmath\updatedresult{gpt128-2pc-and-tau}}
  & \updatedresult{gpt128-2pc-and-shaft}
  & \updatedresult{gpt128-2pc-and-sigma} \\
BERT-base
  & {\bfseries\boldmath\updatedresult{bertbase-2pc-and-tau}}
  & \updatedresult{bertbase-2pc-and-shaft}
  & \updatedresult{bertbase-2pc-and-sigma} \\
BERT-large
  & {\bfseries\boldmath\updatedresult{bertlarge-2pc-and-tau}}
  & \updatedresult{bertlarge-2pc-and-shaft}
  & \updatedresult{bertlarge-2pc-and-sigma} \\
\bottomrule
\end{tabular}
\end{table}

\textbf{Hybrid HE/MPC systems.}
We additionally compare TAU with BLB's A100 measurements of BLB, BumbleBee,
and BOLT under a common network setting
(1~Gbps, 0.3~ms; \Cref{tab:eval-hybrid-context})~\cite{blb2025}.
The published
systems use an A100, whereas TAU uses an L40S; communication is the total for
both parties.

\begin{table}[!htbp]
\centering
\normalsize
\caption{TAU and hybrid HE/MPC systems under BLB's network setting. Bold
marks the best reported value within each model block; speedup compares TAU
with the fastest prior result. \changed{TAU's time follows \Cref{eq:eval-time} with a correlation provider.}}
\label{tab:eval-hybrid-context}
\setlength{\tabcolsep}{2pt}
\begin{tabular}{@{}llrrc@{}}
\toprule
Model & Framework & Time (s) & \shortstack{Comm.\\(GB)} & \shortstack{TAU\\speedup} \\
\midrule
\shortstack[l]{GPT-2\\($m=64$)}
  & TAU       & \textbf{\updatedresult{hybrid-gpt64-tau-time}} & \updatedresult{hybrid-gpt64-tau-comm}
  & \multirow{4}{*}{{\bfseries\boldmath\updatedresult{hybrid-gpt64-time-speedup-vs-fastest-prior}}} \\
  & BLB       & 120  & \textbf{1.5} & \\
  & BumbleBee & 156  & 2.5 & \\
  & BOLT      & 456  & 34.8 & \\
\midrule
BERT-base
  & TAU       & \textbf{\updatedresult{hybrid-bertbase-tau-time}} & \textbf{\updatedresult{hybrid-bertbase-tau-comm}}
  & \multirow{4}{*}{{\bfseries\boldmath\updatedresult{hybrid-bertbase-time-speedup-vs-fastest-prior}}} \\
  & BLB       & 150  & 3.0 & \\
  & BumbleBee & 258  & 5.8 & \\
  & BOLT      & 930  & 63.6 & \\
\midrule
BERT-large
  & TAU       & \textbf{\updatedresult{hybrid-bertlarge-tau-time}} & \textbf{\updatedresult{hybrid-bertlarge-tau-comm}}
  & \multirow{4}{*}{{\bfseries\boldmath\updatedresult{hybrid-bertlarge-time-speedup-vs-fastest-prior}}} \\
  & BLB       & 396  & 7.8 & \\
  & BumbleBee & 582  & 15.2 & \\
  & BOLT      & 2{,}628 & 158.9 & \\
\bottomrule
\end{tabular}
\end{table}

Under the common profile in \Cref{tab:eval-hybrid-context}, TAU is
\updatedresult{hybrid-latency} faster \changed{across the nine comparisons}.  Its communication is
\updatedresult{hybrid-communication}.  Thus, TAU achieves a favorable
computation--communication tradeoff without HE.
\changed{A hybrid system could use HE for linear layers and TAU's protocols for
nonlinearities. We leave this to future work.}

\subsection{Robustness of Constant-Round Softmax}
\label{sec:eval-radix-robustness}

Standard stabilized Softmax protocols securely compute the row maximum,
incurring logarithmic round depth.  SHAFT showed that approximating Softmax
over a fixed logit range reduces this to constant rounds, raising a natural
question: how does accuracy change outside that range?
\RadixSoftmax improves over SHAFT's state-of-the-art constant-round Softmax protocol, but it is also worth comparing how robust the two protocols are as the logit spread grows.

We evaluate fixed-point reference implementations of both protocols against
floating-point Softmax on attention logits from GPT-2 and BERT, using one
parameter setting for each protocol throughout. \Cref{tab:eval-radix-robustness}
reports GPT-2 at length $128$, grouped by logit spread. Appendix~\ref{app:softmax-robustness-method}
describes the sampling procedure.

\begin{table}[!htbp]
  \centering
\normalsize
  \caption{Softmax accuracy by logit spread on GPT-2 attention rows.}
  \label{tab:eval-radix-robustness}
  \setlength{\tabcolsep}{5.5pt}
  \begin{tabular}{lrrrr}
    \toprule
    & \multicolumn{2}{c}{Mean $L_1$ error}
    & \multicolumn{2}{c}{Argmax agreement} \\
    \cmidrule(lr){2-3}\cmidrule(lr){4-5}
    Logit spread ($n$) & SHAFT & TAU & SHAFT & TAU \\
    \midrule
    $\le 8$ \hfill(\resultvalue{robust-le8-count})
      & \resultvalue{robust-le8-shaft-l1}
      & \textbf{\updatedresult{robust-le8-tau-l1}}
      & \resultvalue{robust-le8-shaft-argmax}
      & \resultvalue{robust-le8-tau-argmax} \\
    $8$--$16$ \hfill(\resultvalue{robust-8to16-count})
      & \resultvalue{robust-8to16-shaft-l1}
      & \textbf{\updatedresult{robust-8to16-tau-l1}}
      & \resultvalue{robust-8to16-shaft-argmax}
      & \resultvalue{robust-8to16-tau-argmax} \\
    $16$--$24$ \hfill(\resultvalue{robust-16to24-count})
      & \resultvalue{robust-16to24-shaft-l1}
      & \textbf{\updatedresult{robust-16to24-tau-l1}}
      & \resultvalue{robust-16to24-shaft-argmax}
      & \resultvalue{robust-16to24-tau-argmax} \\
    $24$--$48$ \hfill(\resultvalue{robust-24to48-count})
      & \resultvalue{robust-24to48-shaft-l1}
      & \textbf{\updatedresult{robust-24to48-tau-l1}}
      & \resultvalue{robust-24to48-shaft-argmax}
      & \textbf{\resultvalue{robust-24to48-tau-argmax}} \\
    $>48$ \hfill(\resultvalue{robust-gt48-count})
      & \resultvalue{robust-gt48-shaft-l1}
      & \textbf{\updatedresult{robust-gt48-tau-l1}}
      & \resultvalue{robust-gt48-shaft-argmax}
      & \textbf{\updatedresult{robust-gt48-tau-argmax}} \\
    \midrule
    all \hfill(\resultvalue{robust-all-count})
      & \resultvalue{robust-all-shaft-l1}
      & \textbf{\updatedresult{robust-all-tau-l1}}
      & \resultvalue{robust-all-shaft-argmax}
      & \updatedresult{robust-all-tau-argmax} \\
    \bottomrule
  \end{tabular}
\end{table}

\RadixSoftmax's error remains low through a spread of $48$, whereas SHAFT's
error grows steadily.  For the $20$ rows with spread above $48$,
SHAFT's argmax agreement drops to $70\%$, while \RadixSoftmax retains \changed{$100\%$}.
Averaged over all GPT-2 rows, \RadixSoftmax reduces mean row-$L_1$ error by
\updatedresult{robust-gpt-l1-reduction} while preserving comparable argmax agreement;
on BERT-base, it reduces the error by
\updatedresult{robust-bert-l1-reduction}.  Thus, \RadixSoftmax remains constant-round, nearly halves SHAFT's round count, and remains substantially more accurate as the logit spread grows.

\changed{We checked $16.76$ million attention rows from six models at sequence
lengths up to $2048$. The largest logit in every row fell inside the same
\RadixSoftmax shift window we use ($[-128,128)$). Only $0.049\%$ of all rows contained
a logit below $-128$, and every such row came from GPT-2. \RadixSoftmax gives
those logits zero weight. In each affected row, their combined weight under
exact Softmax was below $2^{-20}$, less than one part in a million
(\Cref{app:logit-range}).}

\Needspace{7\baselineskip}
\subsection{Task Accuracy}
\label{sec:eval-accuracy}

Finally, we test whether TAU preserves model accuracy.  \changed{We run the full two-party protocol on every query of every dataset,
$21{,}396$ model executions in total. SHAFT reports a cleartext fixed-point
evaluation.} \Cref{tab:eval-accuracy} reports the complete SST-2, QNLI, and CoLA
validation sets and the $5{,}153$-example Lambada test set, together with the
published SHAFT and Sigma results~\cite{shaft2025,sigma2024}.  Here, $\Delta$
is the fixed-point result minus the floating-point reference; for CoLA, it is
the difference in Matthews correlation.

\begin{table}[!htbp]
  \centering
  \normalsize
\caption{Task accuracy of TAU, SHAFT, and Sigma relative to floating point.}
  \label{tab:eval-accuracy}
  \setlength{\tabcolsep}{2pt}
  \begin{tabular}{@{}lrrrr@{}}
    \toprule
    Framework & Format ($k/f$) & Float & \changed{Result} & $\Delta$ \\
    \midrule
    \multicolumn{5}{@{}l}{BERT-base SST-2} \\
      TAU & $56/12$ & $92.66\%$ & \updatedresult{acc-sst2-tau-fixed} & \updatedresult{acc-sst2-tau-delta} \\
      SHAFT & $64/16$ & $92.66\%$ & $92.20\%$ & $-0.46$ \\
      Sigma & $50/12$ & $92.55\%$ & $92.55\%$ & $0.00$ \\
    \midrule
    \multicolumn{5}{@{}l}{BERT-base QNLI} \\
      TAU & $56/12$ & $90.77\%$ & \updatedresult{acc-qnli-tau-fixed} & \updatedresult{acc-qnli-tau-delta} \\
      SHAFT & $64/16$ & $90.77\%$ & $90.38\%$ & $-0.39$ \\
      Sigma & $50/12$ & $91.60\%$ & $91.63\%$ & $+0.03$ \\
    \midrule
    \multicolumn{5}{@{}l}{BERT-base CoLA} \\
      TAU & $56/12$ & $0.5778$ & \updatedresult{acc-cola-tau-fixed} & \updatedresult{acc-cola-tau-delta} \\
      SHAFT & $64/16$ & $0.5778$ & $0.5685$ & $-0.0093$ \\
    \midrule
    \multicolumn{5}{@{}l}{BERT-large SST-2} \\
      TAU & $56/12$ & $94.38\%$ & \updatedresult{acc-bertlarge-sst2-tau-fixed} & \updatedresult{acc-bertlarge-sst2-tau-delta} \\
      Sigma & $50/12$ & $93.58\%$ & $93.35\%$ & $-0.23$ \\
    \midrule
    \multicolumn{5}{@{}l}{Lambada ($m=64$)} \\
      TAU & $56/12$ & $26.68\%$ & \updatedresult{acc-lambada64-tau-fixed} & \updatedresult{acc-lambada64-tau-delta} \\
    \midrule
    \multicolumn{5}{@{}l}{Lambada ($m=128$)} \\
      TAU & $56/12$ & $32.52\%$ & \updatedresult{acc-lambada128-tau-fixed} & \updatedresult{acc-lambada128-tau-delta} \\
      Sigma & $50/12$ & $32.46\%$ & $33.28\%$ & $+0.82$ \\
    \bottomrule
  \end{tabular}
\end{table}

TAU changes BERT accuracy by at most \updatedresult{accuracy-bert-change}, CoLA MCC
by \updatedresult{accuracy-cola-change}, and Lambada accuracy by
\updatedresult{accuracy-lambada-change}.
Overall, TAU, SHAFT, and Sigma remain close to their floating-point baselines
without retraining, distillation, or protocol-specific weights.

\section{Related Work}
\label{sec:related-work}

Private neural-network inference spans several complementary approaches. MPC
systems developed scalable fixed-point arithmetic, secret-sharing and
garbled-circuit protocols, mixed-protocol execution, compilers, and general
frameworks~\cite{secureml2017,minionn2017,deepsecure2018,chameleon2018,
aby3_2018,securenn2019,cryptflow2020,falcon2021,mpspdz2020,sirnn2021}. Within arithmetic
secret sharing, FSS-based systems use keys tailored to each nonlinear
function, while non-FSS systems construct nonlinear functions from generic
MPC correlations. Hybrid systems combine HE and
MPC~\cite{gazelle2018,delphi2020,cryptflow2_2020,cheetah2022}, while other work accelerates
secure inference on GPUs~\cite{gforce2021,cryptgpu2021,piranha2022}.

Transformer-specific work spans secret-sharing MPC, with and without FSS,
hybrid HE/MPC, and fully homomorphic encryption for attention and nonlinear
layers~\cite{iron2022,east2025,primer2023,ciphergpt2023,bolt2024,
bumblebee2025,nimbus2024,blb2025,encformer2026,smash2026}.
A recent SoK surveys and re-benchmarks private transformer
inference~\cite{soktransformer2026}. TAU belongs to the non-FSS
secret-sharing line and establishes state-of-the-art secure-inference
performance, as shown in \Cref{sec:evaluation}. Hybrid HE/MPC systems often
reduce communication at the cost of slower execution.
\Cref{tab:eval-hybrid-context} separately compares TAU with published GPU
results for three recent two-party hybrid systems: BLB, BumbleBee, and BOLT.
Although this is not a matched comparison, TAU achieves much lower latency
while remaining competitive in communication, and often reduces both.
FHE-based systems reduce interaction even further, but incur
substantially higher latency~\cite{thex2022,nexus2025,
euston2026,moai2026}. Other
systems lower latency by modifying or retraining the model~\cite{mpcformer2023,
mpcvit2023,secformer2024,sprint2026,secdtd2026}, assuming an honest
majority~\cite{privformer2023,puma2025,mosformer2025} or non-collusion between the model
developer and server~\cite{stip2023}, or revealing predicted activation
sparsity~\cite{comet2025}. TAU uses unmodified checkpoint weights, requires no
protocol-specific retraining or distillation, and reveals no intermediate
activations. Also, its protocols are stated over an arithmetic black box.

The closest state-of-the-art baselines to our work are Sigma and SHAFT.  Sigma uses dealer-generated FSS
material for low-latency transformer nonlinearities~\cite{sigma2024}; related
FSS and DPF systems support low-interaction nonlinear evaluation more
broadly~\cite{llama_math2022,grotto2023}, and SHARK
and LightShark extend this line to active
security~\cite{shark2025,lightshark2026}. SHAFT is the closest secret-sharing
baseline without FSS keys and provides a constant-round Softmax
comparison~\cite{shaft2025}.  TAU obtains lookup-style nonlinear evaluation
from ordinary MPC correlations rather than function-specific FSS keys.

More broadly, to construct an efficient secure inference protocol, TAU develops and optimizes protocols for important MPC operations such as comparison and truncation. A large body of research has been dedicated to these problems. Catrina and Saxena gave probabilistic and exact fixed-point
truncation~\cite{catrina2010}; edaBits~\cite{escudero2020} and
Rabbit~\cite{rabbit2021} support comparison and truncation through mixed
arithmetic--binary representations. Secure lookup-table protocols similarly
evaluate public functions on secret inputs from small
domains~\cite{dessouky2018pushing,bruggemann2023flute,
santos2024curl,ishai2013power,hou2024faster,securelut2026,
sortsweepmirror2026}. Decor moves nonlinear evaluation to
preprocessing by asking a trusted dealer to evaluate each function on random
masks~\cite{decor2026}. TAU instead prepares the required shifted tables
efficiently from general-purpose MPC correlations,
and \IntervalSelect reuses one masked opening across all public thresholds
instead of running an independent comparison for each threshold. \changed{FSS interval containment~\cite{boyle2021function} and Grotto~\cite{grotto2023} also evaluate several intervals with one function-specific key.}

\section{Conclusion}

\rededit{TAU tackles a major bottleneck in secure transformer inference---the
cost of accurately approximating nonlinear functions. We use \IntervalSelect
to test many thresholds at once in GeLU, normalization, and the reciprocal
step of Softmax. Our new \RadixSoftmax protocol chooses a shift in constant
rounds by counting how many logits reach each threshold. This avoids the
$2\lceil\log_2 m\rceil$ rounds a comparison tree needs to find the largest of
$m$ logits. The protocol is significantly faster than the current state of the art in
constant-round Softmax~\cite{shaft2025} and
more accurate when the logits are far apart.}

Across GPT-2 and BERT, TAU \rededit{speeds up complete inference. Compared
with the strongest plain secret-sharing baseline~\cite{shaft2025}, TAU reduces
communication per query by
\resultvalue{gpt64-comm-reduction-vs-shaft} with freshly masked weights and by an
estimated \resultvalue{gpt128-fixedw-comm-reduction-vs-shaft} with fixed weights.}
\rededit{TAU is also \resultvalue{e2e-sigma-lan-speedup} faster than the leading FSS system~\cite{sigma2024}
and uses \resultvalue{e2e-sigma-communication-reduction} less communication.}
Taken together, these results show that TAU evaluates unmodified
models using only the generic correlations of plain secret sharing and moves
most cryptographic work before the query, as FSS does.

\paragraph*{Generative AI Usage}
OpenAI and Anthropic tools assisted with drafting and revising
portions of the manuscript and with
benchmark and artifact tooling.  The author reviewed and edited all prose
and independently checked the implementation, measurements, cited literature,
and reported results.

\bibliographystyle{ACM-Reference-Format}
\bibliography{refs}

\appendix
\crefalias{section}{appendix}
\crefalias{subsection}{appendix}

\section{Selected Nonlinear Parameters}
\label{app:selected-nonlinearity-params}

\rededit{We chose precisions and table sizes by comparing approximation error
and the number of bits each party would send, then calculated how many bits
the largest counts and sums in \RadixSoftmax require.}
\rededit{We fit the GeLU pieces once for GPT-2 ($Q_6$) and once for BERT
($Q_5$) by least squares on $[-4,4]$, use the same exponential table and affine reciprocal
approximation for \RadixSoftmax, scale the normalization table by hidden width,
and use midpoint tangents for the $\tanh$ that only BERT applies before classification.
At setup, the owner of a private model publishes one GeLU comparison width
covering all layers and keeps their measured input ranges private.}

\begin{table}[!htbp]
\centering
\normalsize
\caption{GeLU parameters used for GPT-2 and BERT.}
\label{tab:app-gelu-params}
\begin{tabularx}{\columnwidth}{@{}>{\raggedright\arraybackslash}p{0.30\columnwidth}>{\raggedright\arraybackslash}X@{}}
\toprule
Quantity & Selected value \\
\midrule
Model & GPT-2 \\
Input/reduced precision & $Q_{12}/Q_6$ \\
Polynomial degree & $1$ (affine) \\
Threshold integers &
$-256,-213,-171,-128,$\newline
$-85,-43,0,43,85,128,$\newline
$171,213,256$ \\
Comparison digit width & \changed{$8$-bit low digit and $(b_G-9)$-bit middle digit (\BoolLT)} \\
\rededit{Private-model width} & \rededit{$14$ bits in every layer} \\
\rededit{Public checkpoint widths} & Default $14$ bits; layer $1$ uses $13$ bits,
layers $0$, $3$, $9$, and $10$ use $12$ bits, and layers $4$--$8$ use $11$
bits \\
\midrule
Model & BERT \\
Input/reduced precision & $Q_{12}/Q_5$ \\
Polynomial degree & $1$ (affine) \\
Threshold integers &
$-128,-102,-77,-51,-26,0,$\newline
$26,51,77,102,128$ \\
Comparison digit width & \changed{$8$-bit low digit and $(b_G-9)$-bit middle digit (\BoolLT)} \\
Comparison ring width & $13$ bits \rededit{in every layer} \\
\bottomrule
\end{tabularx}
\end{table}

\begin{table}[!htbp]
\centering
\color{paperchange}
\normalsize
\caption{\changed{GeLU coefficients of Protocol~\ref{prot:gelu}. \rededit{$c_j$ in $Q_q$, $a_{j,1}$ per integer step, $a_{j,0}$ in $Q_{12}$.}}}
\label{tab:app-gelu-coeffs}
\setlength{\tabcolsep}{4pt}
\begin{tabular}{@{}rrrrrrr@{}}
\toprule
& \multicolumn{3}{c}{GPT-2 ($Q_6$)} & \multicolumn{3}{c}{BERT ($Q_5$)} \\
\cmidrule(lr){2-4}\cmidrule(l){5-7}
$j$ & $c_j$ & $a_{j,1}$ & $a_{j,0}$ & $c_j$ & $a_{j,1}$ & $a_{j,0}$ \\
\midrule
$0$ & $0$ & $0$ & $0$ & $0$ & $0$ & $0$ \\
$1$ & $-235$ & $0$ & $-2$ & $-116$ & $0$ & $-3$ \\
$2$ & $-192$ & $-1$ & $-19$ & $-90$ & $-3$ & $-34$ \\
$3$ & $-150$ & $-3$ & $-100$ & $-64$ & $-11$ & $-204$ \\
$4$ & $-107$ & $-7$ & $-333$ & $-39$ & $-14$ & $-552$ \\
$5$ & $-64$ & $-5$ & $-634$ & $-14$ & $26$ & $-508$ \\
$6$ & $-22$ & $16$ & $-453$ & $12$ & $102$ & $1118$ \\
$7$ & $21$ & $48$ & $923$ & $38$ & $142$ & $4375$ \\
$8$ & $64$ & $69$ & $3498$ & $64$ & $139$ & $8063$ \\
$9$ & $106$ & $71$ & $6482$ & $89$ & $131$ & $11421$ \\
$10$ & $149$ & $67$ & $9467$ & $114$ & $128$ & $14652$ \\
$11$ & $192$ & $65$ & $12301$ & $0$ & $128$ & $0$ \\
$12$ & $234$ & $64$ & $15005$ &  & &  \\
$13$ & $0$ & $64$ & $0$ &  & &  \\
\bottomrule
\end{tabular}
\end{table}

\begin{table}[!htbp]
\centering
\normalsize
\caption{Selected \RadixSoftmax parameters.}
\label{tab:app-softmax-params}
\begin{tabularx}{\columnwidth}{@{}>{\raggedright\arraybackslash}p{0.25\columnwidth}>{\raggedright\arraybackslash}X@{}}
\toprule
Symbol & Selected value \\
\midrule
$f$ & $12$ \\
\rededit{Logit / row-maximum range} & \rededit{$[-640,384)$ / $[-128,128)$} \\
\changed{$b$} & \changed{$22$ bits for the input ring} \\
\changed{$w_0,\theta_0$} & \changed{window base $-128$ (a multiple of $4$) and its index $128$} \\
\changed{$M$} & \changed{$2^{b-f-2}=2^8$ for the shift index ring} \\
\changed{$O$} & \changed{offset $(\theta_0 2^{f+2}-2^f w_0)\bmod 2^b$} \\
\changed{Candidates} & \changed{the $64$ multiples of $4$ in $(-128,128]$} \\
$b_c$ & \changed{$\lceil\log_2(m+1)\rceil$ bits for the counts} \\
$b_z$ & \changed{$21$ bits for the shift and the shifted inputs} \\
$b_e$ & \changed{$b_z-(f-q_e)=13$ bits for the unsigned exponent table index} \\
$q_e$ & $4$ fractional bits for the exponent input \\
\changed{$T$} & \changed{$2^8$ entries of $F_e+1$ bits. $T[u]=\lfloor 2^{20}e^{-u/16}\rceil$ for $u\le 254$, $T[255]=0$} \\
$F_e,F_r$ & \changed{$20$},$12$ \changed{fractional bits for the exponent and reciprocal} \\
$q_\alpha,J$ & $q_\alpha=\lceil\log_2m\rceil$, $J=\changed{20}+q_\alpha$ \\
$b_D$ & $2+\lfloor\log_2(m2^{\changed{20}})\rfloor$ bits for the denominator comparisons \\
$(U_j)_{j=1}^{J}$ & $U_j=2^j$ in the $Q_{\changed{20}}$ denominator representation \\
$(\alpha_j)_{j=0}^{J-1}$ & $\alpha_j=2^{J-1-j}$ with $q_\alpha$ fractional bits \\
$(\nu_0,\nu_1)$ & $(11565,-7710)$ in $Q_{12}$ \\
\rededit{Reciprocal relative error} & \rededit{At most $241/4096$ on $[1/2,1]$ before rounding} \\
Exponent-input truncation & $\Trunc^{\mathsf{prob}}_{Q_4}$ in $\Z{21}$\rededit{, $8$ bits dropped, $13$-bit lookup index} \\
Truncation widths & \changed{$(q_\alpha,20,20+q_\alpha)$ for the denominator normalization, affine reciprocal, and output} \\
\bottomrule
\end{tabularx}
\end{table}

\begin{table}[!htbp]
\centering
\normalsize
\caption{LayerNorm/RMSNorm parameters used at hidden widths $768$
and $1024$.}
\label{tab:app-layernorm-params}
\begin{tabularx}{\columnwidth}{@{}>{\raggedright\arraybackslash}p{0.26\columnwidth}>{\raggedright\arraybackslash}X@{}}
\toprule
Symbol & Selected value \\
\midrule
$\varepsilon$ & $10^{-5}$ for GPT-2, $10^{-12}$ for BERT, and $0$ for the standalone measurement \\
$f$ & $12$ \\
$q$ & $12$ \\
$b_W,b_N$ & $37,15$ bits for the two \IntervalSelect inputs \\
$\widehat{H^{-1}}$ &
$43$ for $H=768$ and $32$ for $H=1024$, in $Q_{15}$ \\
$E$ & $21$ power-of-two buckets \\
$W_q$ range & $[2^{15},2^{36})$ in its integer $Q_{12}$ representation \\
$\tau^{(2)}_e$ & $2^{e+15}$ for $e=1,\dots,20$ \\
$\alpha_e$ & $2^{20-e}$ for $e=0,\dots,20$, at precision $Q_{23}$ \\
$\widetilde w$ range & $[4096,8192)$ in $Q_{12}$, corresponding to $[1,2)$ \\
$s$ & $15$ thresholds, giving $16$ normalized intervals \\
$\nu_1,\dots,\nu_s$ &
$4240,\ 4419,\ 4604,\ 4767,\ 4965,\ 5208,$\newline
$5483,\ 5778,\ 6057,\ 6381,\ 6644,\ 6937,$\newline
$7193,\ 7523,\ 7851$ in $Q_{12}$ \\
$T_H[e,r]$ & $21\times16$ in $Q_{12}$\rededit{, with entries}
\rededit{$\lfloor T_{768}[e,r]\sqrt{H/768}\rceil$} \\
Truncation widths &
$15$ (mean), $12$ (squared norm), $23$ (range normalization, \rededit{probabilistic}), and $24/12$ (explicit/folded output) \\
\bottomrule
\end{tabularx}
\end{table}

\begingroup
\renewcommand{\arraystretch}{0.93}
\noindent\begin{tabularx}{\columnwidth}{@{}lX@{}}
\toprule
\multicolumn{2}{@{}l}{\textbf{BERT classification $\tanh$}} \\
\midrule
\rededit{Precision and offset} & \rededit{$Q_{12}$ to $Q_8$, offset $2^3$} \\
\rededit{Comparison width} & $13$ bits \\
\rededit{Intervals and tails} & \rededit{Width $1/4$ on $[-4,4]$, tail values $-1$ and $1$} \\
\rededit{Intercept at $c$} & \changed{$\lfloor 2^{12}\tanh(c/2^8)\rceil$} \\
\rededit{Slope per $Q_8$ step} & \changed{$\lfloor 2^{12}(1-\tanh^2(c/2^8))/2^8\rceil$} \\
\bottomrule
\end{tabularx}
\par\endgroup

\subsection{Softmax Robustness Methodology}
\label{app:softmax-robustness-method}

\noindent\begin{tabularx}{\columnwidth}{@{}lX@{}}
\toprule
\rededit{Workloads} & GPT-2 on Lambada, BERT-base on SST-2 \\
\rededit{Sample per workload} & $2{,}000$ \rededit{rows at length} $128$ \\
\rededit{Entries used} & \rededit{Unmasked logits, at least two per row} \\
\rededit{SHAFT settings} & $[-4,12]$, $16$ ODE iterations, $16$ fractional bits \\
\bottomrule
\end{tabularx}

\section{\changed{Attention Logit Ranges}}
\label{app:logit-range}

\rededit{We checked whether the largest logit in each attention row falls in
the $[-128,128)$ window that \RadixSoftmax uses to choose its shift. For
logits below the window, we used the row maximum to bound the Softmax weight
that \RadixSoftmax drops.}

\begin{table}[!htbp]
\centering
\color{paperchange}
\caption{\changed{Attention logits in six pretrained models.}
\rededit{Ranges cover all attention layers and tested lengths, with eight WikiText-2
test windows per length.} \changed{A row is one query
position of one head.}}
\label{tab:logit-range}
\setlength{\tabcolsep}{4pt}
\begin{tabular}{lrrr}
\toprule
Model & Max. tokens & Row maximum & Lowest logit \\
\midrule
GPT-2 & 1024 & $-10.9$ to $113.0$ & $-298.0$ \\
Qwen3.5-27B & 2048 & $-13.0$ to $27.0$ & $-16.1$ \\
BERT-base & 512 & $0.1$ to $48.8$ & $-67.3$ \\
BERT-large & 512 & $0.0$ to $55.4$ & $-87.0$ \\
DistilBERT & 512 & $0.2$ to $43.9$ & $-73.5$ \\
MiniLM & 512 & $-0.1$ to $83.6$ & $-70.1$ \\
\bottomrule
\end{tabular}
\end{table}

\rededit{Every row maximum fell inside the window (\Cref{tab:logit-range}).
At $1024$ tokens, GPT-2 produced logits below $-128$ in $0.53\%$ of rows.
Its row maxima were at least $-10.9$, so the combined weight of those logits
under exact Softmax was at most $1024\,e^{-128+10.9}<2^{-20}$ per row.}
\changed{On the datasets of \Cref{sec:eval-accuracy}, the
lowest logit is $-140.3$ and the largest row maximum is $57.5$.}

\section{\changed{Interval Selection with Two Digits}}
\label{app:bool-compare}
\begin{protocolspec}[colupper=paperchange,coltitle=paperchange]
\label{prot:bool-lt}
\item[Protocol $\BoolLT_{w\to b}(\sh{x}{w};\tau_1,\dots,\tau_n)$.]
\item[Public parameters.] Ring $\Z{w}$, thresholds $\tau_j\in\Z{w}$, a low
digit of $a=\min(8,w-1)$ bits, a middle digit of $\mu=w-1-a$ bits, and an
output ring $\Z{b}$.
\item[Input.] One shared value $\sh{x}{w}$, with the promise that each
$x-\tau_j$ fits without wrap in $\Z{w}$.
\item[Preprocessing.] A uniform mask $r\in\Z{w}$ with digits
$r_{\mathrm{lo}}=r\bmod 2^a$ and
$r_{\mathrm{mid}}=\floor{r/2^a}\bmod 2^{\mu}$, the bit $\sh{\msb(r)}{1}$, and
point vectors $\sh{e_{r_{\mathrm{lo}}}}{1}$ and $\sh{e_{r_{\mathrm{mid}}}}{1}$
from $\PrepPoint_{a,1}$ and $\PrepPoint_{\mu,1}$. Each party also forms the
local prefix sums $P_{\mathrm{lo}}[v]=\bigoplus_{u\le v}e_{r_{\mathrm{lo}}}[u]=1[r_{\mathrm{lo}}\le v]$
and, likewise, $P_{\mathrm{mid}}$.
\item[Protocol.]
\begin{enumerate}[leftmargin=*]
  \item Open $d=x+r\bmod 2^w$ once.
  \item For each $j$ in parallel, set $y_j=d-\tau_j\bmod 2^w$ with low digit
  $y_j^{\mathrm{lo}}$ and middle digit $y_j^{\mathrm{mid}}$, and read
  locally
  \[
  \begin{aligned}
  \sh{C_j}{1}&=1\oplus\sh{P_{\mathrm{lo}}[y_j^{\mathrm{lo}}]}{1},\\
  \sh{G_j}{1}&=1\oplus\sh{P_{\mathrm{mid}}[y_j^{\mathrm{mid}}]}{1},\\
  \sh{Q_j}{1}&=\sh{e_{r_{\mathrm{mid}}}[y_j^{\mathrm{mid}}]}{1}.
  \end{aligned}
  \]
  \item With one AND per threshold, compute
  \[
  \begin{aligned}
  \sh{c_j}{1}={}&\msb(y_j)\oplus\sh{\msb(r)}{1}\\
  &\oplus\sh{G_j}{1}\oplus\bigl(\sh{Q_j}{1}\wedge\sh{C_j}{1}\bigr),
  \end{aligned}
  \]
  so that $c_j=1[x<\tau_j]$, and output $\BtwoA_b(\sh{c_j}{1})$.
\end{enumerate}
\item[Cost.] One opening of $w$ bits, $n$ ANDs, and $n$ \BtwoA bits in three
online rounds. Preprocessing runs $\PrepSubsetProds$ over $\mathbb Z_2$ for
the two digits. When $\mu=0$, $c_j$ needs no AND.
\end{protocolspec}

\section{\changed{Correctness Preconditions}}
\label{app:preconditions}
\rededit{We checked that the activations in our runs fit the integer widths
and approximation ranges that the protocols require. The remaining bounds in
\Cref{tab:preconditions} follow from public parameters such as the row length.}

\begin{table}[!htbp]
\centering
\color{paperchange}
\small
\caption{\changed{Correctness preconditions.}}
\label{tab:preconditions}
\begin{tabularx}{\columnwidth}{@{}>{\raggedright}X>{\raggedright}p{2.0cm}>{\raggedright\arraybackslash}X@{}}
\toprule
Precondition & Used by & \rededit{Evidence} \\
\midrule
Truncation input in $[-2^{k-2},2^{k-2})$ & signed, same-ring \Trunc & largest observed input about $2^{47}$ in the $56$-bit inference ring (limit $2^{54}$) \\
$x-\tau_j$ fits in $\Z{b_G}$ & GeLU, $\tanh$ & \rededit{measured} \\
Logits in $[-640,384)$, row maximum in $[-128,128)$ & \RadixSoftmax & measured (\Cref{app:logit-range}) \\
Counts below $2^{b_c}$ & \RadixSoftmax & proved from $m$ \\
Distance to the shift in $Q_{12}$ units is in $[1,2^{20}]$ inside the window & \RadixSoftmax & proved from $w_0$, $\theta_0$ \\
Denominator at most $m2^{20}$, below $2^{b_D-1}$ & reciprocal & proved from $m$, $F_e$ \\
$W_q\in[2^{15},2^{36})$ & Norm & measured. Below $2^{15}$ the circuit selects \rededit{the scale $T_H[0,0]$} \\
\bottomrule
\end{tabularx}
\end{table}

\section{\changed{Cost Breakdown}}
\label{app:cost-breakdown}
\rededit{For each GPT-2 or BERT query, we measure TAU's computation time and
count the bytes each party sends during preprocessing and inference
(\Cref{tab:cost-breakdown}). Each query uses fresh preprocessing. Storage
includes the tables each party builds locally.}

\rededit{\textbf{GeLU communication.} Each party prepares tables for the
$8$- and $4$-bit mask digits. In bits sent per input, its cost is}
\[
\rededit{\begin{aligned}
C_{\mathrm{prep}} &= 50+10=60,\\
C_{\mathrm{online}} &= \LaTeXunderbrace{13}_{\text{masked input}}
 +\LaTeXunderbrace{33}_{\text{compare and convert}}
 +\LaTeXunderbrace{104}_{\text{affine product}}.
\end{aligned}}
\]
\rededit{This totals $210$ bits per input, or $9.84$~MiB per party for
$128\times3072$ inputs. Building the two tables takes $247+11=258$ Boolean
products. A direct $13$-bit table would take $8{,}178$ arithmetic products.}

\rededit{\textbf{Fixed model weights.} The parties open the masked weights
once and use fresh input masks and their products with the weight masks for
each query. If a query would otherwise open $N$ weight entries at $w$ bytes
per entry, its communication per party becomes}
\[
\rededit{C_{\mathrm{fixed}}=C_{\mathrm{fresh}}-wN.}
\]
\rededit{We use $w=7$ for TAU and $w=8$ for SHAFT
(\Cref{tab:eval-e2e-main}). GPT-2 opens $\resultvalue{gpt64-weight-elements}$
entries, BERT-base $\resultvalue{bertbase-weight-elements}$ and BERT-large
$\resultvalue{bertlarge-weight-elements}$. These openings account for
\resultvalue{fixedw-tau-weight-share} of TAU's traffic and
\resultvalue{fixedw-shaft-weight-share} of SHAFT's. For Gemma we opened the
weights under their masks before timing the queries.}

\rededit{\textbf{Preprocessing without a provider.} We count the correlations
the parties would generate for one query's nonlinear layers
(\Cref{tab:eval-provider-free}). For TAU, $M$ shared mask bits and $n_b$
multiplication triples of width $b$ cost $M+\sum_b b\,n_b$ AND-triple
equivalents. The triples cover subset products and nonlinear multiplications.
We count SHAFT's correlations in the same units. For Sigma we count two
AES-128 evaluations per DPF tree level, or $2\cdot5{,}120$ ANDs per level,
a lower bound.}

\rededit{\textbf{Provider delivery.} In \Cref{tab:app-delivery} both providers
prepare their data before timing. If a TAU party receives $D$ bytes of tensors
and correlations for table construction, delivery adds $2D/B$ seconds at
bandwidth $B$ (\Cref{eq:eval-time}). Sigma's time covers its transformer
blocks and key delivery. TAU matches Sigma's traffic when
$D=C_{\mathrm{Sigma}}-C_{\mathrm{TAU}}$, using the rounded per-party totals in
\Cref{tab:eval-e2e-main}.}

\begin{table}[!htbp]
\centering
\color{currentchange}
\small
\setlength{\tabcolsep}{3pt}
\caption{\rededit{Estimated LAN time including provider delivery.}}
\label{tab:app-delivery}
\begin{tabular}{@{}lrrrr@{}}
\toprule
& \multicolumn{2}{c}{TAU delivery (GiB/party)}
& \multicolumn{2}{c}{LAN time (s)} \\
\cmidrule(lr){2-3}\cmidrule(l){4-5}
Workload & Assumed $D$ & To match Sigma & TAU & Sigma \\
\midrule
GPT-2 ($m=64$)  & $2.06$ & $5.74$  & $8.20$  & $15.93$ \\
GPT-2 ($m=128$) & $3.22$ & $13.22$ & $11.05$ & $32.57$ \\
BERT-base       & $3.47$ & $16.12$ & $11.28$ & $38.15$ \\
BERT-large      & $9.47$ & $43.34$ & $30.33$ & $102.71$ \\
\bottomrule
\end{tabular}
\end{table}

\section{Simulation Proofs}
\label{app:simulation-proofs}

\rededit{We use the $\ABB$ of \Cref{thm:tau-security-overview}, including
multiplication of a bit by a vector over $\mathbb Z_2$.} The proof applies the preprocessed-gate template,
\PrepSubsetProds, and the \rededit{\Sign and \LTZ} transforms
of~\cite{thresholdfhe2025}.

\paragraph{\rededit{Ideal functionality.}}
\rededit{Given shares of $W$ and $x$, $\mathcal F_{\mathsf{Inf}}^{pp}$ evaluates the
fixed-point circuit on the reconstructed inputs and returns shares of
$y=C_{\mathsf{Inf}}^{pp}(W,x)$.} We model output reconstruction as an
opening. \changed{For probabilistic truncation by $s$ bits, the ideal gate returns shares of $\lfloor z/2^s\rfloor+B$, where $B$ is a fresh bit of mean $(z\bmod 2^s)/2^s$.}

All ideal shared-output functionalities let the simulator choose the corrupted parties' output shares\rededit{. The functionality completes the honest shares to reconstruct the output.}

\begin{lemma}[Masked opening]
\label[lemma]{lem:masked-opening-sim}
Let $G$ be a finite additive group. If a mask $r\in G$ is uniform conditioned on the corrupted preprocessing view $V_{\mathcal C}^{\mathsf{pre}}$ and independent of the online secret $x$, then $x+r$ is uniform over $G$ conditioned on $V_{\mathcal C}^{\mathsf{pre}}$. Public offsets of $x+r$ reveal only those offsets.
\end{lemma}
\begin{proof}
For every view $v$ and every $y\in G$,
\[
\Pr[x+r=y\mid V_{\mathcal C}^{\mathsf{pre}}=v]
=\Pr[r=y-x\mid V_{\mathcal C}^{\mathsf{pre}}=v]=|G|^{-1}.
\]
The offset claim is deterministic postprocessing of this uniform value.
\end{proof}

\begin{lemma}[Local preprocessing transforms]
\label[lemma]{lem:joint-table-prep}
In the $\ABB$-hybrid model, the simulator can perfectly simulate any
deterministic local transform with public coefficients of shared preprocessing
that $\ABB$ generates. If the same mask decomposition yields several tables, the
simulator treats their tuple as one joint local transform.
\end{lemma}
\begin{proof}
The $\ABB$ simulator provides the corrupted parties' shares/messages for all nonlocal steps. The simulator then applies the same local transforms to those simulated shares. The simulator sends no message and opens no value; one joint transform preserves all visible correlations among tables that share a mask.
\end{proof}

\subsection{\rededit{Masked Gates and Point Selection}}

\rededit{For public $F:G\to H$ and fresh $r\in G$, the masked table is
$T[y]=F(y-r)$ and the opening is $x'=x+r$ (\Cref{sec:masked-tables}).}

\begin{lemma}[One-time masked gate]
\label{thm:masked-table-simulation}
If Lemma \ref{lem:joint-table-prep} covers the gate preprocessing,
then one online use realizes the ideal shared-output functionality for $F(x)$.
\end{lemma}
\begin{proof}
Simulate preprocessing by Lemma \ref{lem:joint-table-prep}. Online,
sample $\hat x'\leftarrow G$; Lemma \ref{lem:masked-opening-sim} shows that it
has the same distribution as the real opening. Give the corrupted parties' stored share of $T[\hat x']$ to the ideal functionality as their output share, and let it complete the honest shares to reconstruct $F(x)$.
\end{proof}

\begin{corollary}[Point selection]
\label{thm:point-simulation}
$\PrepPoint_{a,m}$ followed by one
$\PointSelect_{a,m}(\sh{z}{a})$ call realizes the ideal functionality that
returns $(\sh{1[z=u]}{m})_{u\in[2^a]}$. Any public function of $z$ over this
domain follows by an affine combination of these selectors.
\end{corollary}
\begin{proof}
\SubsetProdsToPoint$_a$ locally transforms subset products into
$e_r=(1[u=r])_u$, so Lemma \ref{lem:joint-table-prep} covers preprocessing.
The online step opens $z+r$ once and returns
$e_r[z+r-u]=1[z=u]$ for every $u$. The optional batched \BtwoA call preserves
these bits, and a public affine combination reveals nothing further.
\end{proof}

\rededit{Each digit-\Sign entry is a local linear combination of the mask digit's
point vector, $S_i[v]=\sum_t\Sign(v-t)e_{r_i}[t]$ (\Cref{lem:joint-table-prep}).
The final \LTZ table is a one-time masked gate.}
\rededit{\TR, $\Trunc^{\mathsf{exact}}$, and \LT} are straight-line
compositions of \rededit{a masked input opening, these local reads, the final gate}
and the listed $\ABB$ operations, subject to their
correctness promises. \rededit{Three-input Beaver multiplication likewise uses}
shared randomness, secure
multiplication, affine operations, and openings.

\subsection{Interval Selection Reuse}

Let $\mathcal F_{\mathsf{Interval}}$ take a shared value $x$ and public thresholds $\tau_1<\cdots<\changed{\tau_n}$, under the comparison no-wrap promise, and return shared one-hot interval indicators.

\begin{theorem}[Interval selection reuse]
\label{thm:interval-reuse-simulation}
If the protocol uses one common \changed{mask and set of digit-\Sign tables} only for public
thresholds of the same secret $x$ and uses a fresh final \changed{\LTZ} gate for each
threshold, then \changed{Protocol~\ref{prot:interval-select}} realizes
$\mathcal F_{\mathsf{Interval}}$.
\end{theorem}
\begin{proof}
Jointly simulate \changed{the mask, its top bit and the digit-\Sign tables} by Lemma \ref{lem:joint-table-prep}, and simulate the fresh final \changed{\LTZ} gates by Lemma \ref{thm:masked-table-simulation}. The real protocol opens one value $x'=x+r\bmod 2^k$; sample $\hat x'\leftarrow\Z{k}$ instead and set $\hat z'_j=\hat x'-\tau_j\bmod 2^k$. By Lemma \ref{lem:masked-opening-sim}, these are exactly the real public indices: deterministic public offsets of one uniform opening. The simulator reads the digit-\Sign values locally from the jointly simulated tables and simulates each fresh final \changed{\LTZ} helper opening as a one-time masked gate. Ideal \BtwoA calls and local linear operations convert the comparison shares into one-hot shares; the simulator \rededit{passes} the corrupted output shares to $\mathcal F_{\mathsf{Interval}}$, which completes the honest shares. Thus the real and simulated views are identical.
\end{proof}

\rededit{With a fresh \LTZ gate, another \LT on $x$ can use a new public threshold
and convert to a different output ring with \BtwoA. Reusing a mask for
distinct secrets reveals}
$(x_1+r)-(x_2+r)=x_1-x_2$.

\subsection{\changed{Interval Selection with Two Digits}}

\begin{paperchanges}
\begin{lemma}[Boolean comparison]
\label{lem:boollt-simulation}
If the mask $r$ and its point vectors are used only for public thresholds of
one secret $x$, and every AND and \BtwoA call uses fresh preprocessing, then
$\BoolLT_{w\to b}$ followed by the interval differences realizes
$\mathcal F_{\mathsf{Interval}}$.
\end{lemma}
\begin{proof}
Simulate the point vectors, the bit $\msb(r)$, and their prefix sums as one
joint local transform by \Cref{lem:joint-table-prep}. The only opening of
$x$ is $d=x+r\bmod 2^w$; sample $\hat d\leftarrow\Z{w}$ instead, which has
the real distribution by \Cref{lem:masked-opening-sim}. Every $y_j$ is a
public offset of $\hat d$, and the reads $C_j$, $G_j$, $Q_j$ are local
functions of the simulated shares. The ideal $\ABB$ AND and \BtwoA calls
simulate the remaining openings. The simulator passes the corrupted output
shares to $\mathcal F_{\mathsf{Interval}}$, which completes the honest
shares.
\end{proof}

\rededit{\RadixSoftmax opens} $d_i$, $h_i$, one masked count per candidate, and $a_i$, each under
a fresh uniform mask from its own point-vector preprocessing, together with
the openings inside ideal AND and \BtwoA calls. Probabilistic \Trunc calls use the ideal gate above. The
bits $t_{i,c}$, $u_i$, and $v_i$ are local reads of the point vectors of
$\rho_i$, and the shift $S$ stays shared. Each opening is therefore uniform
for every input row, including rows outside the stated logit range.
\end{paperchanges}

\subsection{Composition to TAU}
\label{app:inference-composition}

\changed{For \Cref{thm:tau-security-overview},} \rededit{the circuit} \changed{uses exact truncation or the ideal probabilistic truncation gate on the stated ranges.}

\begin{proof}[Proof of \Cref{thm:tau-security-overview}]
The results above and the ideal $\ABB$ calls establish the primitive
layer: the listed $\ABB$ operations, one-time masked gates, \rededit{\PointSelect,
\TR}, \Trunc, \LT, \IntervalSelect, \changed{and \BoolLT}.
The higher-level protocols are straight-line
compositions: GeLU uses \Trunc, \changed{$\IntervalSelect^{\mathsf{bool}}$}, and
multiplication; RadixSoftmax uses \Trunc, \changed{\BoolLT, AND, \BtwoA,} \PointSelect,
\IntervalSelect, and multiplication; Norm uses affine operations, \Trunc,
\IntervalSelect, and multiplication; and linear projections use
standard matrix Beaver triples. \rededit{We compose the primitive simulators sequentially and in parallel
to simulate} the whole TAU circuit, and the ideal
functionality \rededit{$\mathcal F_{\mathsf{Inf}}^{pp}$} completes the honest output shares
to reconstruct the circuit output.
\end{proof}

\begin{paperchanges}
\paragraph{Local truncation.}
When measuring against SHAFT, we use local truncation, matching its choice for two-party inference~\cite[footnote~15]{shaft2025}.
\rededit{For a signed share $a$, let $T_s(a)$ be $a/2^s$ rounded toward zero.}
Following Guo et al.~\cite[Sec.~5.1.4]{guo2025geometric}, the functionality takes the two shares $a_0,a_1$ as inputs.
The rounded shares sum to $T_s(a_0)+T_s(a_1)\bmod N$, where $N=2^k$.

\begin{proposition}[Mixed arithmetic with known local rounding operands]
\label{prop:common-mixed}
Use independent additive output pads for each fresh Beaver or outer-product correlation in its stated output ring. In the static semi-honest model, the circuit realizes the same share-input functionality whether the client or the server is corrupted. This guarantee includes the release of the logits.
\end{proposition}
\begin{proof}
Start from the input shares, respecting the assignment of every public constant. For an ordinary arithmetic product sample a uniform additive split of its true output. Draw a whole output vector for a matrix or outer product. Retain its state for each subsequent use. For each fresh table mask draw its true random bits with the prescribed sharings in each ring. For each non-singleton subset $S$ draw a uniform party-zero share $u_S$ of the monomial $\prod_{i\in S}r_i$ and complete the other share by subtraction. Use the actual mask-bit shares for singletons and the public sharing for the empty subset. The local point indicators are the multilinear expansions of $\prod_{j:t_j=1} r_j\prod_{j:t_j=0}(1-r_j)$ in this same basis. A public rotation of a table or a linear combination of its entries now has the actual correlated pair of shares, even for a constant or an even-valued lookup. Do not draw a new entry on a second read. At a masked rescale use its uniform opening $c$ and derive the corresponding mask as $r=(c-z-\mathrm{bias})\bmod N$, with the concrete ring expression in the rescale; where that gate uses an independent full-ring output pad take a fresh split of the resulting quotient. Apply every public affine operation to the two actual shares. At each local site apply $T_s$ separately. Release the designated logits. Each party receives only its own numerical source shares and the public masked indices used in these rules. These local choices are part of the numerical functionality and can be correlated with the logits.

For a fixed corrupt party, a Beaver output share is its product-pad share plus a term fixed by its operand masks and the opened differences. Conditional on the selected output share, sample the remaining fields and solve for this fresh pad. For an outer product the pad is a matrix of independent entries, so the argument samples the entire result at once although the operands are opened once. Induction on the subset recursion yields precisely the monomial shares above. The digit-table identities are local affine maps of that basis and add no independent sharing assumption. A Boolean-to-arithmetic lift with fresh random bit $h$ opens $d=b\oplus h$ and uses the additive sharing of $d+(1-2d)h$; the coefficient $1-2d$ is a unit. Preserve repeated mask handles. For a public-cutoff gate, conditional on its opening, the independent high-part arithmetic pad has unit coefficient in the output share, giving the same conditional simulator. The ideal party's assigned local sources suffice to simulate the masked gates in order. This argument also applies on a finite-ring input outside a fitted range, using its actual modular lookup and rescale. At reconstruction, the received peer share is the ideal logit minus the corrupt recipient's simulated output share. For a party sending only its own share it is already fixed. Thus the same functionality accounts for the full joint view for either corruption. It describes the computed logits together with the locally known rounding choices.
\end{proof}
\end{paperchanges}

\Needspace{9\baselineskip}
\section{\rededit{Preprocessed Gates}}
\label{app:preprocessed-gate-details}

\begin{protocolspec}
\item[Protocol $\PrepSubsetProds_{a,m}$.]
\item[Public parameters.] Bit width $a$, domain $A=2^a$, and output ring $\Z{m}$.
\item[Input.] None.
\item[Output.] A shared uniform mask $\sh{r}{a}$ and shared subset products $\bigl(\sh{p_S}{m}\bigr)_{S\subseteq\{0,\dots,a-1\}}$.
\item[Protocol.]
\begin{enumerate}[leftmargin=*]
  \item Sample independent random bits $r_i$ with correlated sharings
  $(\sh{r_i}{a},\sh{r_i}{m})$ of each bit in $\Z{a}$ and $\Z{m}$. Set
  \[
  \begin{aligned}
  \sh{r}{a}&=\sum_{i=0}^{a-1}2^i\sh{r_i}{a},
  &\sh{p_\emptyset}{m}&=1,\\
  \sh{p_{\{i\}}}{m}&=\sh{r_i}{m}.
  \end{aligned}
  \]
  \item Initialize $I=\{0,\ldots,a-1\}$. For an index set $I$,
  stop when $|I|=1$. Otherwise choose a balanced
  partition $I=I_0\mathbin{\dot\cup}I_1$ and recursively compute the subset
  products within $I_0$ and $I_1$. For every nonempty
  $S_0\subseteq I_0$ and $S_1\subseteq I_1$, compute
  \[
  \sh{p_{S_0\cup S_1}}{m}
  =
  \sh{p_{S_0}}{m}\sh{p_{S_1}}{m},
  \qquad S_0,S_1\ne\emptyset.
  \]
  Copy products contained in one set from its recursive output.
\end{enumerate}
\item[Cost.] With balanced recursion, the protocol uses $A-a-1$
secure multiplications in $\ceil{\log_2 a}$ multiplication rounds. \changed{Each split opens each masked operand vector once. For a Boolean digit of $a=\ell+u$ bits, \rededit{the bit count per party satisfies} $b(1)=0$ and $b(a)=b(\ell)+b(u)+(2^\ell-1)+(2^u-1)$. Thus $b(4)=10$ and $b(8)=50$.}
\end{protocolspec}

\section{\changed{Correctness of Interval Selection}}
\label{app:interval-selection-details}

\begin{theorem}[Correctness of interval selection with reused digit-\Sign tables]
Assume each comparison in \changed{Protocol~\ref{prot:interval-select}} satisfies the no-wrap
condition of \rededit{\Cref{prop:masked-comparison}}. Then \changed{$\IntervalSelect_{k\to k',n+1}$} outputs the
correct one-hot vector for the interval containing $x$.
\end{theorem}
\begin{proof}
By \changed{\Cref{prop:masked-comparison}}, each \rededit{$c_j$} equals $1[x<\tau_j]$.
Since $\tau_1<\cdots<\changed{\tau_n}$, these bits increase monotonically:
\[
0 \le c_1 \le c_2 \le \cdots \le \changed{c_n} \le 1.
\]
The differences in the last step therefore satisfy $\delta_i\in\{0,1\}$ and telescope to
\[
\delta_0+\cdots+\changed{\delta_n}=1.
\]
Exactly one $\delta_i$ is $1$: it is $\delta_0$ when $x<\tau_1$, it is $\delta_i$ when $\tau_i\le x<\tau_{i+1}$, and it is $\changed{\delta_n}$ when $x\ge \changed{\tau_n}$.
\end{proof}

\section{Comparison and Truncation Protocols}
\label{app:comparison-truncation-details}

\rededit{For one threshold $\tau$, $\LT_k(\sh{x}{k};\tau)$ is the first indicator
returned by Protocol~\ref{prot:interval-select} with output ring $\Z{k}$.}

\begin{table}[!htbp]
  \centering
  \normalsize
  \caption{Symbolic costs of the three basic protocols. \rededit{For $\ell$ low bits and digit width $b$, each protocol uses $d=\ceil{\ell/b}$ digit-\Sign tables and one \LTZ table on $c=d+1$ bits. For an $m$-bit truncation output, the final table takes $2^c m$ bits directly or $2^c+(m+1)$ bits in low-storage mode, including the \BtwoA mask.}}
  \label{tab:trunc-lt-costs}
  \begin{tabularx}{\linewidth}{@{}lcXc@{}}
    \toprule
    Protocol & \rededit{Low bits $\ell$} & Online & Rounds \\
    \midrule
    $\TR_{k,f}$ & \rededit{$f$} & $k+c$ opened bits directly; $k+c+1$ in low-storage mode & $2$ / $3$ \\
    $\Trunc^{\mathsf{exact}}_{k,f}$ & \rededit{$f$} & $k+c$ opened bits directly; $k+c+1$ in low-storage mode & $2$ / $3$ \\
    $\LT_k(\sh{x}{k};\tau)$ & \rededit{$k-1$} & $k+c+1$ opened bits & $3$ \\
    \bottomrule
  \end{tabularx}
\end{table}

\rededit{Both truncation protocols adapt Sigma's masked-FSS construction~\cite{sigma2024} to secret sharing.}

\rededit{For each truncation the parties prepare a fresh mask $r=2^f r_1+r_0$,
where $0\le r_0<2^f$. From its bits they share $r$ in $\Z{k}$ and $r_1$ in
the output ring, and form the digit-\Sign tables of $r_0$. They prepare a
fresh \LTZ table for the carry (\Cref{sec:masked-tables}). If its entries are
bits, \BtwoA lifts the carry to the output ring. For same-ring
truncation they also share the top bit $r_{\mathrm{hi}}=\msb(r)$ in $\Z{k}$.}

\begin{protocolspec}
\label{prot:tr}
\item[Protocol $\TR_{k,f}$.]
\item[Public parameters.] Input ring $\Z{k}$ and truncation width $f<k$.
\item[Input.] One shared value $\sh{x}{k}$.
\item[Output.] One shared value $\sh{q}{k-f}$ that represents
$\floor{x/2^f} \bmod 2^{k-f}$.
\item[Protocol.]
\begin{enumerate}[leftmargin=*]
  \item \rededit{Open $x'=x+r\bmod 2^k$. Apply \Cref{lem:sign-of-signs} to the
  low $f$ bits to obtain $\sh{u}{k-f}$ for $u=1[x'\bmod 2^f<r_0]$.}
  \item Compute the public quotient
  \[
  q' = \floor{\frac{x'}{2^f}}.
  \]
  \item Output
  \[
  \TR_{k,f}(\sh{x}{k}) = q' - \sh{r_1}{k-f} - \sh{u}{k-f}.
  \]
\end{enumerate}
\item[Cost.] \rededit{Two online rounds with arithmetic \LTZ entries and three with bit entries (\Cref{tab:trunc-lt-costs}).}
\end{protocolspec}

\begin{protocolspec}
\label{prot:trunc}
\item[Protocol $\Trunc^{\mathsf{exact}}_{k,f}$.]
\item[Public parameters.] Input ring $\Z{k}$, truncation width $f<k-1$, and the promise that the signed representative of $x$ lies in $[-2^{k-2},2^{k-2})$.
\item[Input.] One shared value $\sh{x}{k}$.
\item[Output.] One shared value in $\Z{k}$ that represents the exact
signed truncation $\floor{x/2^f}$.
\item[Protocol.]
\begin{enumerate}[leftmargin=*]
  \item Shift into the nonnegative half-range:
  \[
  \sh{\tilde x}{k} = \sh{x}{k} + 2^{k-2}.
  \]
  \item \rededit{Open $\tilde x'=\tilde x+r\bmod 2^k$. Apply \Cref{lem:sign-of-signs}
  to obtain $\sh{u}{k}$ for $u=1[\tilde x'\bmod 2^f<r_0]$.}
  \item Compute the wrap indicator
  \[
  \sh{w}{k} = \sh{r_{\mathrm{hi}}}{k}\cdot (1-\msb(\tilde x')).
  \]
  \item Output
  \[
  \begin{aligned}
  \Trunc^{\mathsf{exact}}_{k,f}(\sh{x}{k})
  ={}&\floor{\frac{\tilde x'}{2^f}}-\sh{r_1}{k}-\sh{u}{k}\\
  &+2^{k-f}\sh{w}{k}-2^{k-2-f}.
  \end{aligned}
  \]
\end{enumerate}
\item[Cost.] \rededit{As in Protocol~\ref{prot:tr}, since the top bit of the masked opening is public.}
\end{protocolspec}

\begin{theorem}[Correctness of $\TR_{k,f}$]
\label{thm:tr-correctness}
\rededit{$\TR_{k,f}(\sh{x}{k})$ returns shares of $\floor{x/2^f}$ in $\Z{k-f}$.}
\end{theorem}
\begin{proof}
Write $x=q2^f+x_0$ and $r=r_12^f+r_0$, with $x_0,r_0\in\rededit{[2^f]}$, and
let $u=\floor{(x_0+r_0)/2^f}$ denote the \rededit{low-part carry.}
\rededit{This carry is $1[x'\bmod 2^f<r_0]$, which \Cref{lem:sign-of-signs} computes.}
Since $x'=x+r\bmod 2^k$, $\floor{x'/2^f}\equiv q+r_1+u \pmod{2^{k-f}}$. Subtracting $r_1$ and $u$ \rededit{recovers} $q=\floor{x/2^f}$ in $\Z{k-f}$.
\end{proof}

\begin{theorem}[Correctness of $\Trunc^{\mathsf{exact}}_{k,f}$]
\label{thm:trunc-correctness}
\rededit{Assume the signed representative of $x$ lies in $[-2^{k-2},2^{k-2})$.} Then
$\Trunc^{\mathsf{exact}}_{k,f}(\sh{x}{k})$ returns shares of the exact signed truncation
$\floor{x/2^f}$ in $\Z{k}$.
\end{theorem}
\begin{proof}
Let $\tilde x=x+2^{k-2}=q2^f+x_0$ and $r=r_12^f+r_0$, with $x_0,r_0\in\rededit{[2^f]}$. \rededit{By the range assumption,} $\tilde x\in[0,2^{k-1})$, so wrap in $\tilde x+r\bmod 2^k$ occurs exactly when $r_{\mathrm{hi}}=1$ and $\msb(\tilde x')=0$; hence $w$ is the correct wrap bit. For $u=\floor{(x_0+r_0)/2^f}$, $\floor{\tilde x'/2^f}=q+r_1+u-2^{k-f}w$ in $\Z{k}$. The output recovers $q=\floor{\tilde x/2^f}$ and subtracts $2^{k-2-f}$, yielding $\floor{x/2^f}$.
\end{proof}

\begin{theorem}[Correctness of $\LT_k(\cdot;\tau)$]
\label{thm:lt-correctness}
\rededit{Assume $x-\tau$ fits without modular wrap.} Then $\LT_k(\sh{x}{k};\tau)$ returns the
arithmetic bit $1[x<\tau]$.
\end{theorem}
\begin{proof}[\changed{Proof of the theorem and \Cref{prop:masked-comparison}}]
\leavevmode\newline
Let $z=\rededit{(x-\tau)\bmod 2^k}=z_{\mathrm{hi}}2^{k-1}+z_0$ and $r=r_12^{k-1}+r_0$, and let $u=\floor{(z_0+r_0)/2^{k-1}}$. For $z'=z+r\bmod 2^k$, \rededit{$1[z'\bmod 2^{k-1}<r_0]=u$ by \Cref{lem:sign-of-signs}.} \rededit{The} top bit is $\msb(z')=z_{\mathrm{hi}}\oplus r_1\oplus u$. Thus $b=\msb(z')\oplus r_1\oplus u=z_{\mathrm{hi}}$. Under the no-wrap promise, $z_{\mathrm{hi}}$ is the sign bit of the true integer difference $x-\tau$, and the \BtwoA lift preserves the bit.
\end{proof}

\Needspace{18\baselineskip}
\section{Point-Selection Details}
\label{app:point-selection-details}
\begin{protocolbox}[breakable=false]{Local transform $\SubsetProdsToPoint_a$}
\begin{description}[leftmargin=1.2em,style=unboxed,font=\normalfont\itshape,nosep]
\item[Input.] Subset products $(p_S)_{S\subseteq\{0,\dots,a-1\}}$ for a mask $r\in[2^a]$.
\item[Output.] The point vector $e_r=(1[u=r])_{u\in[2^a]}$.
\item[Definition.] For $u=(u_{a-1}\dots u_0)_2$,
\[
e_r[u]=
\prod_{i:u_i=1} r_i
\prod_{i:u_i=0}(1-r_i).
\]
\item[Cost.] Perform the same transform in place by initializing $P[S]=p_S$ and, for each bit $i$, replacing $P[S]$ by $P[S]-P[S\cup\{i\}]$ for every $S$ not containing $i$. Each bit pass updates $2^{a-1}$ entries, so the transform uses exactly $a2^{a-1}$ local additions/subtractions and no secure multiplications or openings.
\end{description}
\end{protocolbox}

\begin{protocolspec}[breakable=false]
\label{prot:prep-point}
\item[Protocol $\PrepPoint_{a,m}$.]
\item[Public parameters.] Domain size $A=2^a$ and output ring $\Z{m}$.
\item[Input.] None.
\item[Output.] A shared mask $\sh{r}{a}$ and a shared point vector $\bigl(\sh{e_r[u]}{m}\bigr)_{u\in[A]}$ with $e_r[u]=1[u=r]$.
\item[Protocol.]
\begin{enumerate}[leftmargin=*]
  \item Run
  \[
  \begin{aligned}
  &(\sh{r}{a},(\sh{p_S}{m})_{S\subseteq\{0,\dots,a-1\}})\\
  &\qquad\leftarrow \PrepSubsetProds_{a,m}.
  \end{aligned}
  \]
  \item Apply $\SubsetProdsToPoint_a$ to obtain the point vector $\bigl(\sh{e_r[u]}{m}\bigr)_{u\in[A]}$.
\end{enumerate}
\item[Cost.] \rededit{Preprocessing uses}
$2^a-a-1$ secure multiplications in $\ceil{\log_2 a}$
multiplication rounds, and $a2^{a-1}$ affine additions/subtractions.
\end{protocolspec}

\end{document}